\documentclass[aps, prx, reprint, superscriptaddress, floatfix]{revtex4-2}
\usepackage{graphicx}
\usepackage{dcolumn}
\usepackage{bm}
\usepackage{physics}
\usepackage{amsfonts}
\usepackage{mathrsfs}
\usepackage{subfigure}
\usepackage[svgnames]{xcolor}
\usepackage[colorlinks=true,linkcolor=NavyBlue,anchorcolor=red,citecolor=NavyBlue, urlcolor=NavyBlue]{hyperref}
\usepackage{color}
\usepackage{xcolor}
\usepackage{ulem}

\DeclareMathAlphabet{\pazocal}{OMS}{zplm}{m}{n}
\usepackage{amsmath}
\usepackage{amssymb}
\usepackage[T1]{fontenc}

\begin{document}


\title{Microscopic Energy Functionals and Collective Modes of Emergent Electronic Order}

\author{Sankha Subhra Bakshi}
\affiliation{Department of Physics, University of Virginia, Charlottesville, Virginia, 22904, USA}

\author{Gia-Wei Chern}
\affiliation{Department of Physics, University of Virginia, Charlottesville, Virginia, 22904, USA}

\date{\today}

\begin{abstract}
We develop a perturbative framework within the adiabatic variational principle for constructing microscopic energy functionals for fluctuations about electronically ordered states. Constrained minimization defines the electronic energy as a functional of the prescribed order-parameter field independently of the choice of electronic solver. The constraining fields vanish at the ordered equilibrium, and their linear variation under spatially varying deformations determines the quadratic energy kernel. Within Hartree--Fock (HF) theory, we linearize the self-consistent orbital equations to obtain explicit kernels for a charge-density wave in the $t$--$V$ model and for spin-density waves in the Hubbard model. For the spin-density waves, the constrained energy supplies the restoring torques for reversible spin precession. In the strong-coupling limit, the square-lattice dispersion recovers the linear Holstein--Primakoff result for the Heisenberg antiferromagnet. At intermediate coupling, the spin-wave branches agree closely with the random-phase approximation where they are well separated from the particle--hole continuum. For the square-lattice N\'eel state, we fit symmetry-allowed quartic terms to constrained HF energies and torques. The resulting classical spin Hamiltonian governs the conservative evolution of thermally sampled configurations and yields spectra in which the spin-wave peaks soften and broaden with increasing temperature.
\end{abstract}

\maketitle

\section{Introduction}
\label{sec:introduction}

Collective excitations about electronically ordered states probe the microscopic interactions that stabilize the order. In charge-density waves (CDWs), spin-density waves (SDWs), superconductors, and pair-density-wave states, these fluctuations reveal the rigidity of the ordered state, its proximity to competing phases, and its coupling to other electronic degrees of freedom~\cite{Gruner1988,Gruner1994,Fradkin2015,Agterberg2020}. When an order parameter has distinct amplitude and phase degrees of freedom, their fluctuations can probe different parts of the excitation spectrum~\cite{PekkerVarma2015}. SDW order provides a particularly instructive example. It is widespread in correlated materials, where it can compete or coexist with charge order and superconductivity~\cite{Scalapino2012,Fradkin2015}. Its collective spin excitations connect microscopic electronic interactions to experimentally measured magnetic spectra~\cite{Coldea2001,DallaPiazza2015}. Interactions between these modes govern finite-amplitude dynamics and contribute to temperature-dependent frequency shifts and line broadening.

In the Mott regime, eliminating high-energy charge fluctuations yields an effective Hamiltonian for the remaining local degrees of freedom. For the half-filled single-band Hubbard model, the leading nontrivial order in $t_{\rm nn}/U$, the ratio of nearest-neighbor hopping to onsite repulsion, gives the Heisenberg model. Higher orders generate further-neighbor exchange and multispin interactions~\cite{Auerbach1994,MacDonald1988,Delannoy2005}. Expanding about a magnetically ordered state in the Holstein--Primakoff representation gives the linear spin-wave spectrum at quadratic order and magnon interactions at higher orders~\cite{HolsteinPrimakoff1940,Oguchi1960,Chernyshev2009}. Generalized spin-wave and flavor-wave methods extend this strategy to larger local Hilbert spaces, where the collective modes can include orbitons, coupled spin and orbital excitations, and fluctuations of multipolar order~\cite{Papanicolaou1988,VanDenBrink1998,Muniz2014}. The resulting low-energy description relies on an energy separation between these collective modes and charge excitations.

At intermediate coupling, appreciable charge fluctuations motivate retaining the electronic degrees of freedom in calculations of magnetic excitations. Approaches to the resulting spectra include exact diagonalization, determinant quantum Monte Carlo, and electronic response methods~\cite{Dagotto1994,White1989,Niyazi2021,Seibold2004,Savrasov1998,Buczek2011,CaoSpin2018,Ding2025}. Computational cost often limits the accessible system sizes or favors formulations that exploit translational symmetry. The time-dependent variational principle (TDVP) provides a framework for real-time calculations and has been used with tensor-network states to study dynamical correlations and excitation spectra~\cite{Haegeman2011,Paeckel2019,Vanderstraeten2015}. Applied to Slater determinants, the same principle yields time-dependent Hartree--Fock (TDHF), in which the orbitals evolve in a self-consistent field. Linearizing this evolution about a stationary Hartree--Fock state gives the random-phase approximation (RPA)~\cite{Thouless1960,Thouless1961}. The resulting susceptibility captures both collective spin modes and the particle--hole continuum and has been used to study collinear and noncollinear Hubbard SDWs~\cite{Schrieffer1989,Singh1990b,Cote1995,Singh2005}.

When the collective motion is slow on the electronic time scale, the electronic state can adjust adiabatically to the instantaneous order-parameter configuration. For magnetic excitations, separation of the collective modes from the particle--hole continuum can support this approximation. The adiabatic variational principle (AVP) uses constrained electronic states to describe the dynamics of emergent electronic order~\cite{Yang2026b}. Minimizing the electronic energy at each fixed configuration of the order-parameter fields defines a constrained energy functional. The construction accommodates different broken symmetries through the choice of fields, such as local charge and spin densities, bond observables, or pairing amplitudes. The variational definition is independent of the electronic solver and extends to finite temperature through constrained free-energy minimization.

A local expansion about an ordered equilibrium gives an explicit representation of this functional, with coefficients that can be obtained perturbatively or fitted to constrained energies and forces. Together with the equations of motion for the retained fields, the quadratic part determines the harmonic dynamics, and the higher-order terms describe interactions between fluctuations. For an SDW, the constrained energy serves as an effective spin Hamiltonian whose derivatives yield the torques driving spin precession. For other types of electronic order, the same construction provides the conjugate forces for the corresponding collective dynamics.

Constrained Hartree--Fock and density-functional calculations have long used Lagrange multipliers to map energy surfaces as functions of prescribed collective variables~\cite{Bassichis1971,Flocard1973,Dederichs1984,Kaduk2012}. The constraining fields are conjugate to these variables, and their variation links the local curvature of the energy surface to the static electronic response~\cite{ORegan2016}. In first-principles magnetism, electronic-structure calculations also provide a basis for constructing effective spin Hamiltonians. Pairwise exchange parameters can be extracted from the energy response to infinitesimal rotations of local moments~\cite{Liechtenstein1987}. For a wider range of spin configurations, one can choose a set of interactions, including terms beyond bilinear Heisenberg exchange, and fit their coefficients to calculated energies or constraining fields~\cite{Drautz2004,Drautz2005,Jacobsson2022}.

In this work, we expand the constrained free energy about electronically ordered states in powers of spatially varying order-parameter deviations. Within Hartree--Fock theory, the linearized orbital response yields the quadratic energy kernels for a square-lattice CDW in the $t$--$V$ model and for collinear and noncollinear SDWs in the Hubbard model. We use the spin kernels to calculate the collective-mode dispersions. For the square-lattice N\'eel state, we extend the spin Hamiltonian beyond quadratic order by fitting symmetry-allowed interactions to constrained energies and torques. We sample configurations from its Boltzmann distribution and evolve them under conservative spin dynamics~\cite{LandauKrech1999}. The resulting spectra show that the spin-wave peaks soften and broaden as temperature increases.

The remainder of this paper is organized as follows. Section~\ref{sec:constrained-functionals} defines the constrained energy functional and formulates its expansion about an ordered state independently of the electronic solver. Section~\ref{sec:cdw} develops the perturbation framework within MF-AVP and illustrates it for the square-lattice CDW in the $t$--$V$ model. Section~\ref{sec:sdw-modes} applies the framework to SDWs and compares the spin-wave spectra with the Heisenberg limit and with RPA. Section~\ref{sec:thermal-spectra} extends the SDW energy beyond harmonic order and uses it to study thermal spin dynamics in the N\'eel state. Section~\ref{sec:discussion} discusses extensions and open questions. The appendices give details of the perturbative calculations, fitting procedures, and numerical implementation.

\section{Constrained energy functionals near ordered states}
\label{sec:constrained-functionals}

The restoring forces for collective motion about an ordered state depend on how the electrons rearrange when the order-parameter field is deformed. A local change in the field can induce an electronic response over many sites, so the energy cost of a deformation generally depends on the entire configuration. If the microscopic electronic state adjusts on a time scale short compared with the collective motion, this response can be determined at each instant for a fixed configuration of the field. The adiabatic variational principle (AVP) implements this separation of time scales by associating each configuration with a constrained electronic state in which the remaining degrees of freedom are allowed to relax~\cite{Yang2026b}. The free energy of this state defines the functional from which the collective forces are obtained.

Consider an interacting lattice Hamiltonian $\hat{\mathcal H}$ and a set of local observables $\hat A_i^\alpha$, where $i$ labels the site and $\alpha$ labels the retained charge, spin, or other components. The order-parameter configuration $\bm\phi$ is specified by their expectation values,
\begin{equation}
\label{eq:avp-order-parameter}
\phi_i^\alpha
=\langle\hat A_i^\alpha\rangle_{\hat\rho}
=\mathrm{Tr}(\hat\rho\,\hat A_i^\alpha).
\end{equation}
For a prescribed $\bm\phi$, the adiabatic state $\hat\rho[\bm\phi]$ minimizes the electronic free energy subject to Eq.~\eqref{eq:avp-order-parameter}. Evaluating the free energy at this constrained minimum defines
\begin{equation}
\label{eq:avp-constrained-free-energy}
	F_{\rm AVP}[\bm\phi]\equiv F[\bm\phi] = \mathcal F[\hat\rho[\bm\phi]],
\end{equation}
where $\mathcal F[\hat\rho]=\mathrm{Tr}(\hat\rho\,\hat{\mathcal H})+T\,\mathrm{Tr}(\hat\rho\ln\hat\rho)$ is the free energy of the original electronic Hamiltonian evaluated in the state $\hat\rho$, and $k_{\rm B}=1$. Because the microscopic state is optimized separately for each configuration, $F$ incorporates the electronic relaxation that accompanies changes in the order-parameter field.

To determine $\hat\rho[\bm\phi]$, we introduce a Lagrange multiplier $f_i^\alpha$ for each prescribed expectation value~\cite{Dederichs1984,Yang2026b}. The constrained optimization over normalized density matrices is formulated in terms of the Lagrangian
\begin{equation}
\label{eq:avp-energy-lagrangian}
	\mathcal L = \mathcal F[\hat\rho] + \sum_{i,\alpha} f_i^\alpha \bigl[\mathrm{Tr}(\hat\rho\,\hat A_i^\alpha)-\phi_i^\alpha\bigr].
\end{equation}
At fixed $\bm f$, the terms that depend on $\hat\rho$ constitute the free-energy functional for the deformed Hamiltonian
\begin{equation}
	\hat{\mathcal H}^{*}[\bm f] = \hat{\mathcal H} + \sum_{i,\alpha} f_i^\alpha \hat A_i^\alpha.
\end{equation}
For unrestricted variation over density matrices, the minimizer at finite electronic temperature is the Gibbs state
\begin{equation}
	\hat\rho[\bm\phi] = \frac{e^{-\beta\hat{\mathcal H}^{*}[\bm f]}}{Z[\bm f]},
\end{equation}
where $\beta=1/T$ and $Z[\bm f]=\mathrm{Tr}\,e^{-\beta\hat{\mathcal H}^{*}[\bm f]}$. The fields are adjusted until the expectation values in this state reproduce the prescribed configuration $\bm\phi$. This determines the optimized density matrix and the fields required to realize the configuration together, a relation that allows the energy to be expressed in either the field or the order-parameter variables.

The free energy $\mathcal G[\bm f]=-T\ln Z[\bm f]$ includes the contribution of the fields to the energy of the constrained state. Subtracting their expectation value gives the free energy as a function of the prescribed configuration through the Legendre relation
\begin{equation}
	F[\bm\phi]=\mathcal G[\bm f]-\sum_{i,\alpha}f_i^\alpha\phi_i^\alpha.
\end{equation}
Thus $F[\bm\phi]$ is the free energy of the original Hamiltonian in the constrained state. In the zero-electronic-temperature limit used below, it reduces to the constrained expectation value of $\hat{\mathcal H}$.

At fixed temperature, $\partial\mathcal G/\partial f_i^\alpha=\phi_i^\alpha$ for the fields that realize $\bm\phi$. Along a smooth branch of constrained solutions, the terms proportional to $df_i^\alpha$ therefore cancel in $dF$, leaving $dF=-\sum_{i,\alpha}f_i^\alpha\,d\phi_i^\alpha$. The multipliers are thus the thermodynamic forces conjugate to the order-parameter components~\cite{ORegan2016,Yang2026b},
\begin{equation}
\label{eq:avp-conjugate-force}
	f_i^\alpha[\bm\phi]=-\frac{\partial F}{\partial\phi_i^\alpha}.
\end{equation}
This identity concerns the derivative of the same variational free energy that defines the constrained state. The distinction matters when a calculation obtains constraining fields from an auxiliary one-particle Hamiltonian and evaluates the energy with a separate functional, as discussed for first-principles spin dynamics in Ref.~\cite{Streib2020}. In relaxational time-dependent Ginzburg--Landau and related phase-field models, kinetic coefficients convert the free-energy forces into rates of change of the order-parameter field~\cite{Hohenberg1977,Bray1994,Chen2002}. Familiar examples of continuum free energies include the microscopically derived Ginzburg--Landau functional for superconductivity and the Landau theory of CDWs~\cite{Gorkov1959,Mamillan75}. The AVP gives the forces a microscopic expression through the fields that enforce the constraints on the electronic state. The same forces also enter reversible collective motion. For the SDWs considered below, the spin commutation relations give rise to precessional torques on the local moments, so the variation of the conjugate fields about an ordered state determines the restoring torques for spin waves.

For a general configuration, the conjugate forces are obtained by solving the constrained electronic problem for that configuration. Near an ordered state, a local expansion of $F$ provides a way to evaluate the forces for a range of small deformations. Let $\bm\phi^{(0)}$ be the order-parameter configuration of an ordered reference state obtained with the constraining fields set to zero. We denote the corresponding reference free energy by $F_0=F[\bm\phi^{(0)}]$. Since $\bm f[\bm\phi^{(0)}]=\bm 0$, the first variation of $F$ vanishes there. On a smooth branch of constrained solutions, the expansion in $\delta\bm\phi=\bm\phi-\bm\phi^{(0)}$ therefore takes the form
\begin{equation}
\label{eq:avp-local-expansion}
	F[\bm\phi] = F_0 + \frac{1}{2}\sum_{i,\alpha,j,\beta} K_{ij}^{\alpha\beta}\,\delta\phi_i^\alpha\,\delta\phi_j^\beta + O(\|\delta\bm\phi\|^3),
\end{equation}
where the quadratic kernel is
\begin{equation}
\label{eq:avp-quadratic-kernel}
	K_{ij}^{\alpha\beta} = \left.\frac{\partial^2 F}{\partial\phi_i^\alpha\,\partial\phi_j^\beta}\right|_{\bm\phi^{(0)}} 
	= -\left.\frac{\partial f_i^\alpha}{\partial\phi_j^\beta}\right|_{\bm\phi^{(0)}} .
\end{equation}
The expansion is organized by the amplitude of the deformation at fixed microscopic couplings. The spatial profile of $\delta\bm\phi$ can be arbitrary within the retained variables. In particular, the off-site elements of $K$ describe how a deformation at one site changes the restoring force at another. The quadratic functional thus determines the linear restoring forces for spatially varying fluctuations, while successive powers of $\delta\bm\phi$ give the nonlinear corrections at finite amplitude.

The quadratic kernel can be obtained from the response of the ordered state to a small constraining field. This response is defined with the electronic state reoptimized at each field, so it includes the changes in all electronic degrees of freedom allowed by the chosen variational space. The static susceptibility on the ordered branch is
\begin{equation}
\label{eq:avp-static-susceptibility}
\chi_{ij}^{\alpha\beta}
=
\left.
\frac{\partial\phi_i^\alpha}{\partial f_j^\beta}
\right|_{\bm f=\bm 0},
\end{equation}
and Eq.~\eqref{eq:avp-quadratic-kernel} gives $\bm K=-\bm\chi^{-1}$ wherever the field and order-parameter variations can be inverted. For example, at fixed particle number a uniform charge field leaves the density unchanged, so the corresponding direction is omitted. In a Hartree--Fock, Bogoliubov--de Gennes, or Gutzwiller calculation, the response can be found by perturbing the self-consistent equations. The same force relation connects the quartic energy to the cubic variation of the constraining fields. Obtaining those terms requires tracking the nonlinear readjustment of the electronic state through third order, making a direct calculation considerably more involved.

Higher-order coefficients can also be extracted by fitting constrained energies or forces for a set of small, finite deformations. Such a fit requires two truncations, one in the power of the deformation and the other in the spatial range of the couplings. The range restriction can be the more consequential approximation because even low-order terms can couple distant sites. Within these truncations, the symmetries of the ordered reference restrict the allowed terms, and the constrained calculations determine their coefficients. The resulting polynomial gives an explicit energy functional for nearby configurations, from which the conjugate forces follow by differentiation.

The same free-energy expansion gives the forces for dynamics near the ordered state. Write $\bm\phi(t)=\bm\phi^{(0)}+\delta\bm\phi(t)$. Since the reference is time independent, the Markovian AVP equation of motion~\cite{Yang2026b} takes the form
\begin{equation}
\label{eq:avp-order-parameter-dynamics}
\frac{d\,\delta\bm\phi}{dt}
=\bigl(\mathcal R[\bm\phi]-\bm\Gamma[\bm\phi]\bigr)
\frac{\partial F}{\partial\bm\phi}+\bm\eta(t).
\end{equation}
The antisymmetric tensor $\mathcal R$ generates reversible motion and is determined by the commutators of the retained observables in the cases considered here. The symmetric, positive-semidefinite tensor $\bm\Gamma$ governs dissipation, and $\bm\eta(t)$ represents fluctuations from the eliminated degrees of freedom.

The free energy is stationary at the ordered reference, so $\left.\partial F/\partial\bm\phi\right|_{\bm\phi=\bm\phi^{(0)}}=\bm 0$. At the displaced configuration $\bm\phi^{(0)}+\delta\bm\phi$, the gradient is $\bm K\,\delta\bm\phi+O(\|\delta\bm\phi\|^2)$. Since the gradient vanishes at the reference, changes in $\mathcal R$ and $\bm\Gamma$ contribute only at higher order. The linearized deterministic dynamics therefore obeys
\begin{equation}
\label{eq:avp-linearized-dynamics}
\frac{d\,\delta\bm\phi}{dt}
=\bigl(\mathcal R_0-\bm\Gamma_0\bigr)\bm K\,\delta\bm\phi,
\end{equation}
where $\mathcal R_0$ and $\bm\Gamma_0$ are evaluated at $\bm\phi^{(0)}$. The quadratic kernel thus gives the restoring forces for both the density relaxation and the transverse spin dynamics studied below.

\section{Perturbative energy functionals within MF-AVP}
\label{sec:cdw}

To evaluate the static susceptibility in Eq.~\eqref{eq:avp-static-susceptibility}, we use the mean-field implementation of the adiabatic variational principle (MF-AVP)~\cite{Yang2026b}. We first calculate how the retained observables respond to a probe of the ordered mean-field Hamiltonian with its potential held fixed. We then allow this potential to change with the electronic state and determine how the resulting feedback modifies the response. The square-lattice CDW in the $t$--$V$ model illustrates how this procedure yields an explicit momentum-space energy kernel.

\subsection{Perturbation about an ordered reference state}
\label{subsec:mf-avp-perturbation}

At zero electronic temperature, MF-AVP implements the constrained minimization by varying the occupied orbitals of a Slater determinant at fixed particle number. The determinant $|\Psi_G\rangle$ is specified by its one-particle density matrix $G$, with elements $G_{ij}^{\sigma\sigma'}=\langle\hat c_{j,\sigma'}^\dagger\hat c_{i,\sigma}\rangle$ when spin is included. Its variational energy is $E_{\rm HF}[G]=\langle\Psi_G|\hat{\mathcal H}|\Psi_G\rangle$. For a Slater determinant, the constraints of Eq.~\eqref{eq:avp-order-parameter} take the form $\mathrm{Tr}(GA_i^\alpha)=\phi_i^\alpha$, where $A_i^\alpha$ is the one-particle matrix of $\hat A_i^\alpha$.

In terms of $G$, the energy Lagrangian in Eq.~\eqref{eq:avp-energy-lagrangian} takes the form $E_{\rm HF}[G]+\sum_{i,\alpha}f_i^\alpha[\mathrm{Tr}(GA_i^\alpha)-\phi_i^\alpha]$. The first variation of $E_{\rm HF}[G]$ defines the mean-field Hamiltonian through $\delta E_{\rm HF}=\mathrm{Tr}(H_{\rm HF}[G]\delta G)$. At fixed $\bm f$, the constraint terms are linear in $G$, so their variation adds the corresponding one-particle potential. The constrained one-particle Hamiltonian is therefore
\begin{equation}
\label{eq:mf-avp-constrained-hamiltonian}
H^*[G,\bm f]=H_{\rm HF}[G]+\sum_{i,\alpha}f_i^\alpha A_i^\alpha.
\end{equation}
Stationarity under orbital rotations gives $[H^*[G,\bm f],G]=0$. The occupied subspace of $G$ is therefore invariant under $H^*$, and its orbitals can be chosen as eigenstates of the same Hamiltonian whose mean-field potential they generate. Along with this self-consistency condition, the multipliers $\bm f$ must be adjusted so that the occupied orbitals reproduce the prescribed expectation values.

The static susceptibility in Eq.~\eqref{eq:avp-static-susceptibility} includes the readjustment of the mean-field potential. Its calculation begins with the response of the ordered reference when that potential is held fixed. We take the configuration $\bm\phi^{(0)}$ to be realized at $\bm f=\bm 0$ by a Slater determinant with density matrix $G_0$ and one-particle Hamiltonian $H_0=H_{\rm HF}[G_0]$. We perturb $H_0$ by an external potential $\delta H_{\rm ext}=\sum_{j,\beta}v_j^\beta A_j^\beta$, so that the probe couples to the same observables that define the order parameter.

For the gapped reference states considered here, the occupied and empty subspaces remain separated under a small perturbation. Expanding the projector condition $G^2=G$ gives $G_0\delta G+\delta G G_0=\delta G$, so $\delta G$ contains only matrix elements between occupied and empty orbitals. For a one-particle perturbation $\delta H$, the linearized stationarity condition $[H_0,\delta G]+[\delta H,G_0]=0$ gives
\begin{equation}
\label{eq:mf-avp-orbital-response}
\delta G=
\sum_{\substack{a\in\mathrm{occ}\\ b\in\mathrm{emp}}}
\frac{|b\rangle\langle b|\delta H|a\rangle\langle a|+\mathrm{H.c.}}
     {\epsilon_a-\epsilon_b}.
\end{equation}
In the bare-response calculation, $\delta H=\delta H_{\rm ext}$ is the independently applied probe, and the mean-field potential is held fixed at its reference value. The indices $a$ and $b$ label occupied and empty orbitals of $H_0$, with energies $\epsilon_a$ and $\epsilon_b$, respectively.

The change in the order parameter follows from $\delta\phi_i^\alpha=\mathrm{Tr}(A_i^\alpha\delta G)$, the variation of Eq.~\eqref{eq:avp-order-parameter} for a Slater determinant. The bare susceptibility $\bm\chi_0$ relates this change to the applied fields,
\begin{equation}
\label{eq:mf-avp-channel-response}
\delta\bm\phi=\bm\chi_0\bm v.
\end{equation}
Each entry $(\chi_0)_{ij}^{\alpha\beta}$ gives the response of $\phi_i^\alpha$ to the field $v_j^\beta$. Taking the trace of Eq.~\eqref{eq:mf-avp-orbital-response} with $A_i^\alpha$ and collecting the coefficient of $v_j^\beta$ gives
\begin{equation}
\label{eq:mf-avp-bare-susceptibility}
(\chi_0)_{ij}^{\alpha\beta}
=
2\,\mathrm{Re}
\sum_{\substack{a\in\mathrm{occ}\\ b\in\mathrm{emp}}}
\frac{\langle a|A_i^\alpha|b\rangle
      \langle b|A_j^\beta|a\rangle}
     {\epsilon_a-\epsilon_b}.
\end{equation}
The matrix element of $A_j^\beta$ determines how the field $v_j^\beta$ drives a given occupied--empty transition, and the matrix element of $A_i^\alpha$ determines that transition's contribution to the observable at site $i$. The eigenstates and energies in $\bm\chi_0$ already include the equilibrium mean field of the ordered state. Holding that potential fixed isolates the orbital response before the deformation induces any further change in the HF potential.

In the constrained problem, we prescribe the deformation and determine the fields required to sustain it. We write $\delta\bm\phi=\epsilon\bm u$, with the spatial profile $\bm u$ held fixed as the amplitude $\epsilon$ varies. The change $\delta G=G-G_0$ now shifts the self-consistent potential, and the constraining fields supply the additional potential needed to realize the prescribed expectation values. Since $\delta G$ and $\bm f$ vanish at the reference state, the first-order change in the one-particle Hamiltonian is
\begin{equation}
\label{eq:mf-avp-perturbation-hamiltonian}
\delta H=\mathcal V_{\rm HF}[\delta G]+\sum_{i,\alpha}f_i^\alpha A_i^\alpha.
\end{equation}
Here $\mathcal V_{\rm HF}[\delta G]$ is the term linear in $\delta G$ in the expansion $H_{\rm HF}[G_0+\delta G]=H_0+\mathcal V_{\rm HF}[\delta G]+O(\|\delta G\|^2)$. Since $H_{\rm HF}[G]$ is the first derivative of $E_{\rm HF}[G]$, this linear map is the Hartree--Fock Hessian evaluated at $G_0$. It acts on the full density-matrix variation, including off-diagonal elements that can change the exchange potential.

Equation~\eqref{eq:mf-avp-orbital-response} now uses the total perturbation in Eq.~\eqref{eq:mf-avp-perturbation-hamiltonian}. Together with $\mathrm{Tr}(A_i^\alpha\delta G)=\delta\phi_i^\alpha$, this gives coupled linear equations for $\delta G$ and $\bm f$. If the retained expectation values determine the induced potential and that potential couples through the same operators $A_i^\alpha$, the equations close in the retained variables. We define the feedback matrix $\bm W$ by
\begin{equation}
\label{eq:mf-avp-channel-feedback}
\mathcal V_{\rm HF}[\delta G]
=\sum_{i,\alpha}(\bm W\delta\bm\phi)_i^\alpha A_i^\alpha.
\end{equation}
Each entry of $\bm W$ gives the change in one coefficient of the HF potential per unit change in a retained expectation value. Site densities suffice in the Hartree calculation for the CDW, and local charge and spin densities suffice in the on-site Hubbard HF calculation. Interactions with an intersite exchange potential can require retaining bond expectation values as well.

The constraining field in Eq.~\eqref{eq:mf-avp-perturbation-hamiltonian} couples through the same operators. Adding its coefficients to those of the induced potential gives the total field
\begin{equation}
\label{eq:mf-avp-total-field}
\bm v=\bm f+\bm W\delta\bm\phi.
\end{equation}
The bare response in Eq.~\eqref{eq:mf-avp-channel-response} now acts on this total field. Self-consistency requires $\delta\bm\phi=\bm\chi_0(\bm f+\bm W\delta\bm\phi)$, since the deformation produced by the total field also generates the induced part of that field. Solving for the response to $\bm f$ gives the full static susceptibility defined in Eq.~\eqref{eq:avp-static-susceptibility},
\begin{equation}
\label{eq:mf-avp-channel-static-response}
\delta\bm\phi=\bm\chi\,\bm f,
\qquad
\bm\chi=(\bm 1-\bm\chi_0\bm W)^{-1}\bm\chi_0.
\end{equation}
Using the force convention in Eq.~\eqref{eq:avp-conjugate-force}, the quadratic kernel defined in Eq.~\eqref{eq:avp-quadratic-kernel} follows as
\begin{equation}
\label{eq:mf-avp-aux-kernel}
\bm f=-\bm K\,\delta\bm\phi,
\qquad
\bm K=-\bm\chi^{-1}=\bm W-\bm\chi_0^{-1}.
\end{equation}
The inverses act on the accessible response subspace. At fixed particle number, for example, that subspace excludes the uniform charge direction. A global spin rotation of an ordered SDW can make $\bm 1-\bm\chi_0\bm W$ singular. For a prescribed deformation, the relation $\delta\bm\phi=\bm\chi_0(\bm f+\bm W\delta\bm\phi)$ still gives the force directly wherever $\bm\chi_0$ is invertible on that subspace. The expression $\bm W-\bm\chi_0^{-1}$ then gives the curvature, including its zero along a symmetry rotation.

\subsection{Square-lattice CDW in the \texorpdfstring{$t$--$V$}{t--V} model}
\label{subsec:cdw-tv}

To illustrate the perturbative construction, we apply it to the checkerboard CDW in the spinless $t$--$V$ model. We consider half filling on the square lattice, with nearest-neighbor hopping $t_{\rm nn}$ and repulsion $V$~\cite{Cheng2023,Yang2026b},
\begin{equation}
\label{eq:cdw-hamiltonian}
\hat{\mathcal H}=-t_{\rm nn}\sum_{\langle ij\rangle}
(\hat c_i^\dagger\hat c_j+\mathrm{H.c.})
+V\sum_{\langle ij\rangle}\hat n_i\hat n_j,
\end{equation}
where $\hat n_i=\hat c_i^\dagger\hat c_i$ and each bond is counted once. We retain the Hartree density channel of the Slater-determinant energy, so the interaction contribution is $V\sum_{\langle ij\rangle}G_{ii}G_{jj}$. The operators $A_i$ in Eq.~\eqref{eq:mf-avp-constrained-hamiltonian} are then the site projectors $|i\rangle\langle i|$. The checkerboard reference has density $n_i^{(0)}=1/2+\delta n(-1)^{x_i+y_i}$ and ordering vector $\bm Q=(\pi,\pi)$. We denote the nearest neighbors of site $i$ by $\mathcal N(i)$.

We define the square-lattice nearest-neighbor form factor
\begin{equation}
\label{eq:square-lattice-form-factor}
\gamma_{\mathbf p}=\frac{1}{2}(\cos p_x+\cos p_y),
\end{equation}
so that summation over the four nearest neighbors multiplies a Fourier component by $4\gamma_{\mathbf p}$. After dropping the uniform Hartree shift $2V$ derived in Sec.~\ref{app:cdw-orbital-response}, the reference Hamiltonian in the folded basis $(|\mathbf k\rangle,|\mathbf k+\bm Q\rangle)$ is
\begin{equation}
\label{eq:cdw-reference-hamiltonian}
H_0(\mathbf k)=\xi_{\mathbf k}\tau_z-\Delta_c\tau_x,
\qquad
\xi_{\mathbf k}=-4t_{\rm nn}\gamma_{\mathbf k},
\end{equation}
Here $\tau_x$ and $\tau_z$ act in the folded momentum basis. The staggered Hartree potential $\Delta_c=4V\delta n$ opens a gap $2\Delta_c$, and the bands have energies $\pm E_{\mathbf k}$ with $E_{\mathbf k}=(\xi_{\mathbf k}^2+\Delta_c^2)^{1/2}$. The occupied lower band determines $\delta n$ self-consistently through Eq.~\eqref{eq:app-cdw-gap}. Here and below $N$ is the number of sites.

The Hartree approximation simplifies the feedback in Eq.~\eqref{eq:mf-avp-perturbation-hamiltonian}. At a prescribed deformation $\delta n_i=n_i-n_i^{(0)}$, the constraint sets the diagonal of $\delta G$ to $\delta n_i$. The induced potential thus depends only on the constrained variables and acts through the same site projectors as the fields $f_i$. We can write $\delta H=\sum_i v_i A_i$ with the total site potential
\begin{equation}
\label{eq:cdw-source-decomposition}
v_i=f_i+\sum_j W_{ij}\delta n_j,
\qquad
W_{ij}=
\begin{cases}
V, & j\in\mathcal N(i),\\
0, & \text{otherwise}.
\end{cases}
\end{equation}
Equation~\eqref{eq:cdw-source-decomposition} identifies the nearest-neighbor Hartree feedback $\bm W$ in Eq.~\eqref{eq:mf-avp-channel-feedback}. The site projectors also give the density vertices in the bare susceptibility of Eq.~\eqref{eq:mf-avp-bare-susceptibility}. The checkerboard symmetry simplifies the evaluation of this response.

\begin{figure}[t]
\centering
\includegraphics[width=0.99\columnwidth]{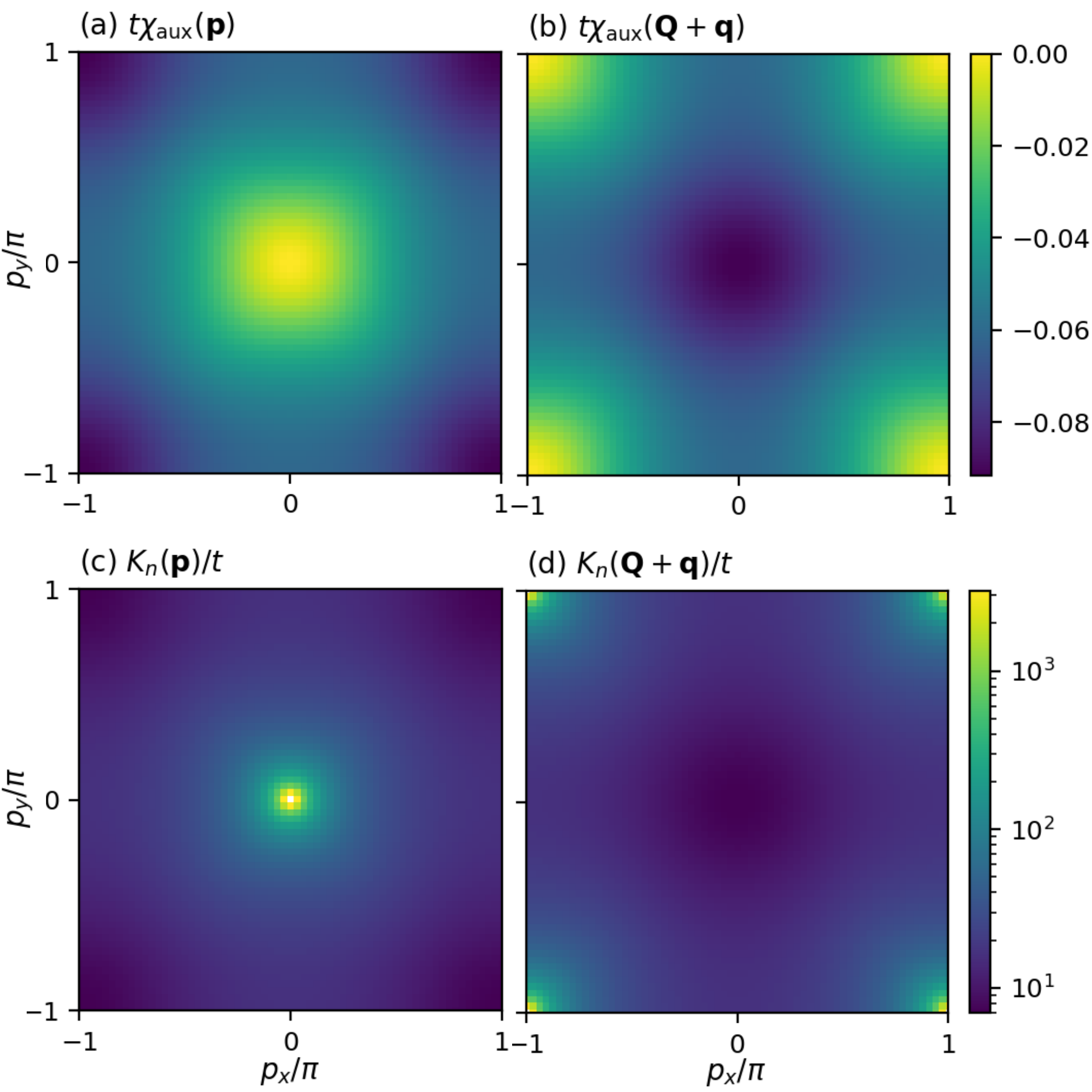}
\caption{Auxiliary density response and quadratic energy kernel of the half-filled square-lattice CDW at $V/t_{\rm nn}=1$. Panels (a) and (b) show $t_{\rm nn}\chi_0$ (labeled $t\chi_{\rm aux}$ in the plots), and panels (c) and (d) show $K_n/t_{\rm nn}$ on a logarithmic color scale. The left column uses the density momentum $\mathbf p$. The right column shows the same quantities in coordinates $\mathbf q=\mathbf p-\bm Q$ centered on the checkerboard ordering vector $\bm Q=(\pi,\pi)$. The uniform density mode $\mathbf p=\mathbf 0$ is excluded from the kernel at fixed filling.}
\label{fig:cdw-maps}
\end{figure}

A one-site translation followed by particle--hole conjugation leaves the checkerboard reference invariant. Each density vertex changes sign under particle--hole conjugation, so the product of the two vertices in $\bm\chi_0$ is invariant. The density response therefore depends only on site separation and is diagonal in the original Brillouin zone. With $\delta n_{\mathbf p}=N^{-1/2}\sum_i e^{-i\mathbf p\cdot\mathbf r_i}\delta n_i$ and the same convention for $v_{\mathbf p}$, Eq.~\eqref{eq:mf-avp-channel-response} becomes $\delta n_{\mathbf p}=\chi_0(\mathbf p)v_{\mathbf p}$. A density vertex transfers momentum $\mathbf p$, so the occupied--empty sum in Eq.~\eqref{eq:mf-avp-bare-susceptibility} involves transitions from the occupied lower band to the empty upper band at the shifted momentum. Evaluating the two density matrix elements in the folded basis gives
\begin{equation}
\label{eq:cdw-aux-response}
\chi_0(\mathbf p)=-\frac{1}{2N}\sum_{\mathbf k\in\mathrm{BZ}}
\frac{\mathcal C_{\mathbf k,\mathbf p}}{E_{\mathbf k}+E_{\mathbf k+\mathbf p}},
\end{equation}
where the interband coherence factor is
\[
\mathcal C_{\mathbf k,\mathbf p}=1-
\frac{\xi_{\mathbf k}\xi_{\mathbf k+\mathbf p}+\Delta_c^2}
{E_{\mathbf k}E_{\mathbf k+\mathbf p}}.
\]
This factor measures the overlap of the two folded-band spinors under the density vertex. At $\mathbf p=\mathbf 0$, it vanishes for every $\mathbf k$, as expected for a uniform potential at fixed particle number. The prescribed deformations have $\sum_i\delta n_i=0$, so $\chi_0(\mathbf p)$ is inverted only for the nonuniform modes.

In momentum space, the Hartree feedback in Eq.~\eqref{eq:cdw-source-decomposition} becomes $W(\mathbf p)=4V\gamma_{\mathbf p}$. Both the feedback and the bare susceptibility are scalar in each momentum channel, so Eq.~\eqref{eq:mf-avp-aux-kernel} gives
\begin{equation}
\label{eq:cdw-density-kernel}
K_n(\mathbf p)=4V\gamma_{\mathbf p}-\frac{1}{\chi_0(\mathbf p)},
\qquad \mathbf p\ne\mathbf 0.
\end{equation}
The inverse-response term is the energy cost of rearranging the occupied orbitals to realize the prescribed density. The term $4V\gamma_{\mathbf p}$ is the curvature of the Hartree interaction. With the Fourier normalization above, Eq.~\eqref{eq:avp-local-expansion} becomes a sum of independent energy costs for the Fourier components,
\begin{equation}
\label{eq:cdw-quadratic-functional}
F[\bm n]=F_0+\frac{1}{2}\sum_{\mathbf p\ne\mathbf 0}
K_n(\mathbf p)|\delta n_{\mathbf p}|^2+O(\|\delta\bm n\|^3).
\end{equation}
Appendix~\ref{app:cdw-perturbation} gives the derivation of the folded-band matrix elements and the normalization of the momentum sum, as well as the real-space form of the restricted inverse.

Figure~\ref{fig:cdw-maps} shows how the energy cost varies with the spatial pattern of the density deformation. In panels (a) and (b), the magnitude of the auxiliary response is largest at $\bm Q$, where the orbital contribution $-1/\chi_0$ to the kernel is smallest. The Hartree contribution also favors this wavevector, taking its minimum value $-4V$ because $\gamma_{\bm Q}=-1$. The two contributions thus place the minimum of $K_n$ at the checkerboard ordering vector, as shown in panels (c) and (d). In the right-hand panels, small $\mathbf q$ describes a slowly varying modulation of the checkerboard amplitude, with $\mathbf q=\mathbf 0$ corresponding to the same amplitude change throughout the lattice.

\begin{figure}[t]
\centering
\includegraphics[width=0.9\columnwidth]{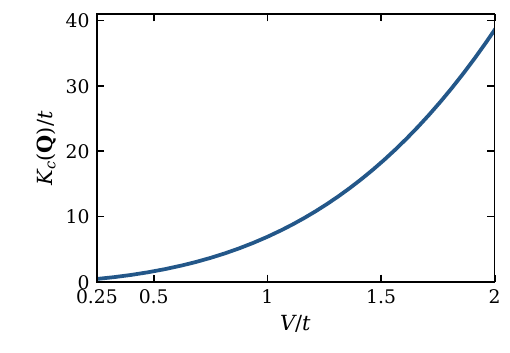}
\caption{Checkerboard amplitude curvature $K_c(\bm Q)/t_{\rm nn}$ as a function of $V/t_{\rm nn}$ for the half-filled square-lattice $t$--$V$ model. Here $K_c(\bm Q)=K_n(\bm Q)$ is evaluated about the self-consistent ordered reference at each $V/t_{\rm nn}$. The coefficient of the squared change in staggered density in the energy per site is $K_c(\bm Q)/2$.}
\label{fig:cdw-ordering-stiffness}
\end{figure}

At the ordering vector, $\xi_{\mathbf k+\bm Q}=-\xi_{\mathbf k}$, and Eq.~\eqref{eq:cdw-aux-response} reduces to
\[
\chi_0(\bm Q)=-\frac{1}{2N}\sum_{\mathbf k\in\mathrm{BZ}}
\frac{\xi_{\mathbf k}^2}{E_{\mathbf k}^3}.
\]
For the ordered solution, $\xi_{\mathbf k}^2/E_{\mathbf k}^3<E_{\mathbf k}^{-1}$, so Eq.~\eqref{eq:app-cdw-gap} implies $-1/\chi_0(\bm Q)>4V$. The resulting amplitude curvature $K_c(\bm Q)\equiv K_n(\bm Q)=-4V-1/\chi_0(\bm Q)$ is therefore positive. As $V/t_{\rm nn}$ increases, the larger gap suppresses the interband density response at $\bm Q$. Across the range shown in Fig.~\ref{fig:cdw-ordering-stiffness}, the increase in the inverse-response contribution outweighs the decrease in the Hartree contribution. The CDW thus becomes increasingly resistant to changes in the magnitude of the staggered density.

The local density operators commute, so the reversible tensor in Eq.~\eqref{eq:avp-order-parameter-dynamics} vanishes for these collective variables. At fixed filling, a uniform shift of the constraining fields leaves the electronic state unchanged. We choose the fields to satisfy $\sum_i f_i=0$ and use the deterministic Model-A relaxation law $\dot n_i=\Gamma f_i$, with a site-independent coefficient $\Gamma>0$~\cite{Hohenberg1977,Yang2026b}. This evolution preserves the total density. The linearized equation~\eqref{eq:avp-linearized-dynamics} gives, for the nonuniform Fourier modes,
\begin{equation}
\label{eq:cdw-linear-relaxation}
\frac{d}{dt}\delta n_{\mathbf p}
=-\Gamma K_n(\mathbf p)\,\delta n_{\mathbf p},
\qquad \mathbf p\ne\mathbf 0 .
\end{equation}
Each Fourier component therefore decays independently about the stable ordered state, with a rate $\Gamma K_n(\mathbf p)$. A spatially uniform change in the checkerboard amplitude corresponds to $\mathbf p=\bm Q$ and has relaxation time $[\Gamma K_c(\bm Q)]^{-1}$. For the parameters in Fig.~\ref{fig:cdw-maps}, the minimum of $K_n$ makes this the slowest relaxing density mode for a common $\Gamma$. At fixed $\Gamma$, the increase in amplitude curvature in Fig.~\ref{fig:cdw-ordering-stiffness} corresponds to a shorter relaxation time for this mode. In the SDW case, the same construction gives a spin kernel whose conjugate fields drive precession and support propagating modes.

\section{Collective spin modes of Hubbard SDWs}
\label{sec:sdw-modes}

The CDW example showed how the perturbative energy kernel determines the restoring forces for density relaxation. For an SDW, the same construction also gives the torques that drive reversible spin precession. This dynamics follows from the local spin commutators and supports propagating spin waves. We begin with the square-lattice N\'eel state, where longitudinal and transverse spin deformations can be treated separately, and then turn to collinear and noncollinear order on the triangular lattice.

\subsection{Hubbard model and quadratic spin stiffness}
\label{subsec:sdw-kernel}

We consider the half-filled repulsive Hubbard model on the square and triangular lattices,
\begin{equation}
\label{eq:sdw-hubbard}
\hat{\mathcal H}=-t_{\rm nn}\sum_{\langle ij\rangle,\sigma}
(\hat c_{i\sigma}^\dagger\hat c_{j\sigma}+\mathrm{H.c.})
+U\sum_i\hat n_{i\uparrow}\hat n_{i\downarrow},
\end{equation}
where $t_{\rm nn}>0$ is the nearest-neighbor hopping. We use $\hbar=1$ and measure distances in units of the lattice spacing $a$. The prescribed local magnetization is $\mathbf m_i=\langle\hat{\mathbf s}_i\rangle$, with $\hat{\mathbf s}_i=\hat c_i^\dagger\boldsymbol{\sigma}\hat c_i/2$. The corresponding one-particle operators are $A_i^\alpha=|i\rangle\langle i|\otimes\sigma^\alpha/2$, where $\alpha=x,y,z$.

Within MF-AVP, the trial state is specified by the one-particle density matrix $G$. Its local density and spin expectation values are denoted by $n_i[G]$ and $\mathbf s_i[G]$, respectively. Evaluating the Hubbard interaction in a Slater determinant gives the spin-rotation-invariant Hartree--Fock energy
\begin{equation}
\label{eq:sdw-hf-energy}
E_{\rm HF}[G]=\mathrm{Tr}(H_tG)
+U\sum_i\left(\frac{n_i[G]^2}{4}-|\mathbf s_i[G]|^2\right),
\end{equation}
where $H_t$ is the hopping matrix. Specializing the constrained minimization of Sec.~\ref{subsec:mf-avp-perturbation} to prescribed local moments gives
\begin{equation}
\label{eq:sdw-lagrangian}
\mathcal L=E_{\rm HF}[G]
+\sum_i\mathbf b_i\cdot\bigl(\mathbf s_i[G]-\mathbf m_i\bigr).
\end{equation}
The multipliers $\mathbf b_i$ enforce $\mathbf s_i[G]=\mathbf m_i$, while the local charge can adjust at fixed total particle number. Varying the energy gives the local Hartree potential $Un_i[G]/2$ and the exchange potential $-U\mathbf s_i[G]\cdot\boldsymbol{\sigma}$. The constraint adds the spin potential $\mathbf b_i\cdot\boldsymbol{\sigma}/2$. The occupied orbitals of the resulting one-particle Hamiltonian must generate the same charge and spin densities that enter these potentials.

For the square-lattice N\'eel reference, the local moments are $\mathbf m_i^{(0)}=m_s(-1)^{x_i+y_i}\hat{\mathbf z}$, with ordering vector $\bm Q=(\pi,\pi)$. This reference is self-consistent at $\mathbf b_i=\mathbf 0$. Its density is uniform, $n_i[G_0]=1$, so the Hartree potential gives a common shift $U/2$. After dropping this shift, the reference Hamiltonian in the folded momentum and spin basis is
\begin{equation}
\label{eq:sdw-reference-hamiltonian}
H_0(\mathbf k)=\xi_{\mathbf k}\tau_z\otimes\mathbf 1
-\Delta_s\tau_x\otimes\sigma_z,
\qquad \Delta_s=Um_s.
\end{equation}
Here $\tau_x$ and $\tau_z$ act on $(|\mathbf k\rangle,|\mathbf k+\bm Q\rangle)$, and $\sigma_z$ acts on spin. The dispersion $\xi_{\mathbf k}=-4t_{\rm nn}\gamma_{\mathbf k}$ uses the same form factor as in Eq.~\eqref{eq:square-lattice-form-factor}. Both spin projections have energies $\pm E_{\mathbf k}$ with $E_{\mathbf k}=(\xi_{\mathbf k}^2+\Delta_s^2)^{1/2}$. The occupied lower bands fix $m_s$ through the gap equation~\eqref{eq:app-neel-gap}.

To find the field required to sustain a small spin deformation, we linearize the potentials about this reference. The spin-preserving particle--hole transformation $\hat c_i\mapsto(-1)^{x_i+y_i}i\sigma^y(\hat c_i^\dagger)^{\mathsf T}$ leaves the half-filled N\'eel reference invariant. The spin operators are even under this transformation, while $\hat n_i-1$ is odd. The mixed charge--spin response therefore vanishes, and the Hartree potential has no first-order change under a spin deformation. Using $\delta\mathbf s_i=\delta\mathbf m_i$, the local perturbation is
\begin{equation}
\label{eq:sdw-spin-perturbation}
\delta H_i=(\mathbf b_i-2U\delta\mathbf m_i)\cdot
\frac{\boldsymbol{\sigma}}{2}.
\end{equation}
The coefficient of $\delta\mathbf m_i$ identifies the Hubbard feedback $\bm W_s=-2U\bm 1$. The other input to the quadratic kernel in Eq.~\eqref{eq:mf-avp-aux-kernel} is the bare spin susceptibility, which we evaluate using the eigenstates of $H_0(\mathbf k)$.

\begin{figure*}[t]
\centering
\includegraphics[width=0.85\textwidth]{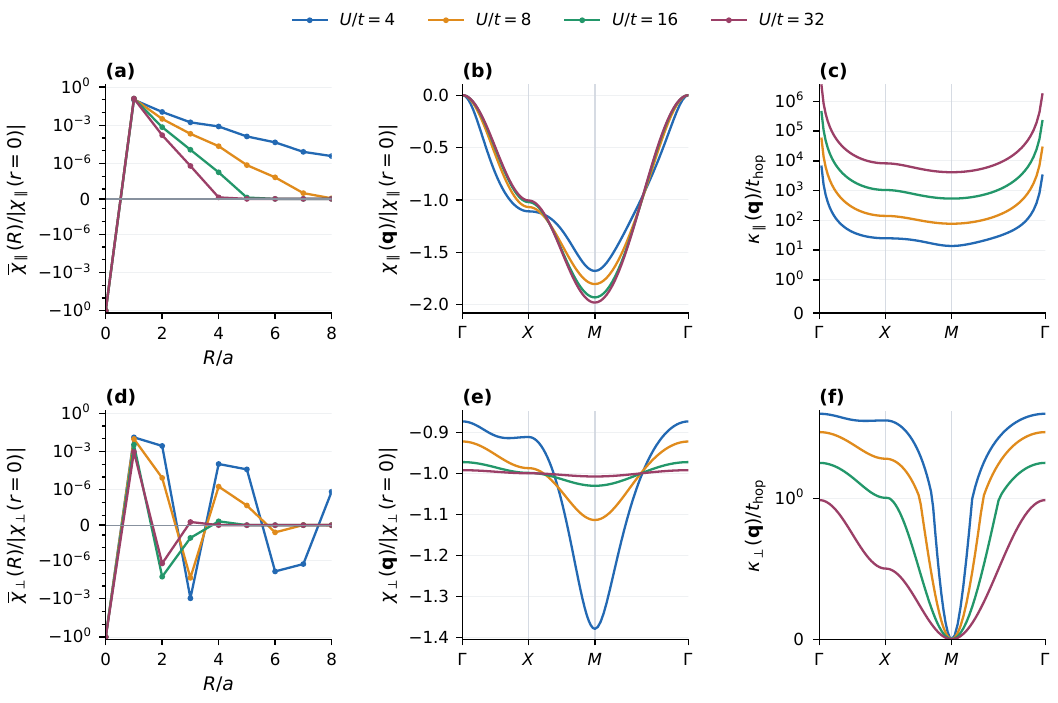}
\caption{Static spin response and quadratic energy curvature of the square-lattice N\'eel state for $U/t_{\rm nn}=4,8,16,32$. Panels (a)--(c) show the longitudinal channel, and (d)--(f) show the transverse channel. From left to right, the panels show the signed real-space response averaged over annuli, the momentum-space response along $\Gamma$--$X$--$M$--$\Gamma$, and the corresponding curvature $K_\alpha/t_{\rm nn}$, labeled $\kappa_\alpha/t_{\rm hop}$ on the axes. The fixed-reference spin response $\chi_{0,\alpha}$ in each channel is normalized by the magnitude of its onsite value. Here $X=(\pi,0)$ and $M=\bm Q=(\pi,\pi)$. The uniform longitudinal mode is excluded from the curvature.}
\label{fig:sdw-response}
\end{figure*}

The N\'eel reference separates the static spin response into one longitudinal and two equivalent transverse channels. A one-site translation accompanied by a $\pi$ spin rotation that reverses the ordered axis leaves the reference invariant. In each diagonal spin channel the two vertices transform with the same sign, so the susceptibility depends only on the site separation and is diagonal in the original Brillouin zone. We evaluate the occupied--empty sum in Eq.~\eqref{eq:mf-avp-bare-susceptibility} using the eigenstates of $H_0(\mathbf k)$ in Eq.~\eqref{eq:sdw-reference-hamiltonian}. A longitudinal spin vertex connects orbitals with the same spin projection, whereas a transverse vertex connects opposite spin projections. The two channels thus have the common form
\begin{equation}
\label{eq:neel-aux-response}
\chi_{0,\alpha}(\mathbf q)
=-\frac{1}{4N}\sum_{\mathbf k\in\mathrm{BZ}}
\frac{\mathcal C_\alpha(\mathbf k,\mathbf q)}{E_{\mathbf k}+E_{\mathbf k+\mathbf q}},
\qquad \alpha=\parallel,\perp,
\end{equation}
where the interband coherence factor is
\[
\mathcal C_\alpha(\mathbf k,\mathbf q)
=1-\frac{\xi_{\mathbf k}\xi_{\mathbf k+\mathbf q}+s_\alpha\Delta_s^2}
{E_{\mathbf k}E_{\mathbf k+\mathbf q}}.
\]
The sign $s_\parallel=+1$ comes from transitions between orbitals in the same spin sector, and $s_\perp=-1$ from transitions between opposite spin sectors. The transverse susceptibility is for a single Cartesian component. Combining the bare response with the Hubbard feedback $\bm W_s=-2U\bm 1$ gives the longitudinal and transverse components of the same quadratic kernel defined in Eq.~\eqref{eq:avp-quadratic-kernel},
\begin{equation}
\label{eq:neel-spin-curvatures}
K_\alpha(\mathbf q)=-2U-\frac{1}{\chi_{0,\alpha}(\mathbf q)},
\qquad \alpha=\parallel,\perp.
\end{equation}

For a deformation $\delta\mathbf m_i=\mathbf m_i-\mathbf m_i^{(0)}$ of the ordered reference, Eq.~\eqref{eq:avp-local-expansion} gives the spin functional
\begin{equation}
\label{eq:sdw-spin-expansion}
F[\mathbf m]=F_0+\frac{1}{2}\sum_{ij,\alpha\beta}K_{s,ij}^{\alpha\beta}\,\delta m_i^\alpha\,\delta m_j^\beta+O(\|\delta\mathbf m\|^3).
\end{equation}
Here $F_0=F[\mathbf m^{(0)}]$ and $\bm K_s$ is the kernel of the spin functional at fixed total particle number. For the N\'eel state, its Fourier components are $K_\parallel$ for the $z$ component and $K_\perp$ for each of the $x$ and $y$ components. The same kernel gives the linear forces through Eq.~\eqref{eq:avp-conjugate-force}, $b_i^\alpha=-\sum_{j,\beta}K_{s,ij}^{\alpha\beta}\delta m_j^\beta$, which are the fields entering the precession equation.

A spatially uniform longitudinal source leaves the occupied subspace unchanged, so $\chi_{0,\parallel}(\mathbf 0)=0$ and this direction is excluded from the inverse. At the ordering vector, $\xi_{\mathbf k+\bm Q}=-\xi_{\mathbf k}$ gives $\mathcal C_\perp(\mathbf k,\bm Q)=2$. The gap equation~\eqref{eq:app-neel-gap} then gives $\chi_{0,\perp}(\bm Q)=-1/(2U)$. The two contributions to $K_\perp(\bm Q)$ cancel exactly because a staggered transverse deformation at $\bm Q$ is an infinitesimal global rotation of the N\'eel vector. Appendix~\ref{app:sdw-perturbation} gives the folded-band derivation and the response matrices for the other ordered states.

The top row of Fig.~\ref{fig:sdw-response} shows the response to changes in the moment magnitude. The offsite longitudinal response in panel (a) falls off more rapidly with distance as $U/t_{\rm nn}$ increases. Even at large $U/t_{\rm nn}$, offsite contributions remain appreciable relative to the onsite response. This is reflected in panel (b), where the normalized susceptibility varies substantially along the momentum path, from zero at $\Gamma$ to its most negative value at $M$. The corresponding curvature in panel (c) grows strongly with $U/t_{\rm nn}$, even at its minimum near $M$. It rises steeply as the momentum approaches $\Gamma$, consistent with the vanishing longitudinal response to a uniform field.

The transverse channel in the bottom row governs rotations of the ordered moments. Panel (d) shows a signed offsite response that oscillates with distance at weaker coupling and becomes increasingly localized as $U/t_{\rm nn}$ grows. As the onsite contribution comes to dominate, the normalized momentum response in panel (e) becomes nearly flat. The small momentum dependence of this response nevertheless sets the scale of the transverse curvature in panel (f). At large $U/t_{\rm nn}$, the leading onsite inverse-response contribution $2U$ cancels the interaction term $-2U$, leaving a momentum-dependent curvature on the exchange scale. This curvature decreases away from $M$ as the exchange scale falls with increasing $U$, and remains exactly zero at $M$ for every coupling shown. It supplies the restoring torques for spatially varying rotations of the ordered moments.

\begin{figure*}[t]
\centering
\includegraphics[width=0.97\textwidth]{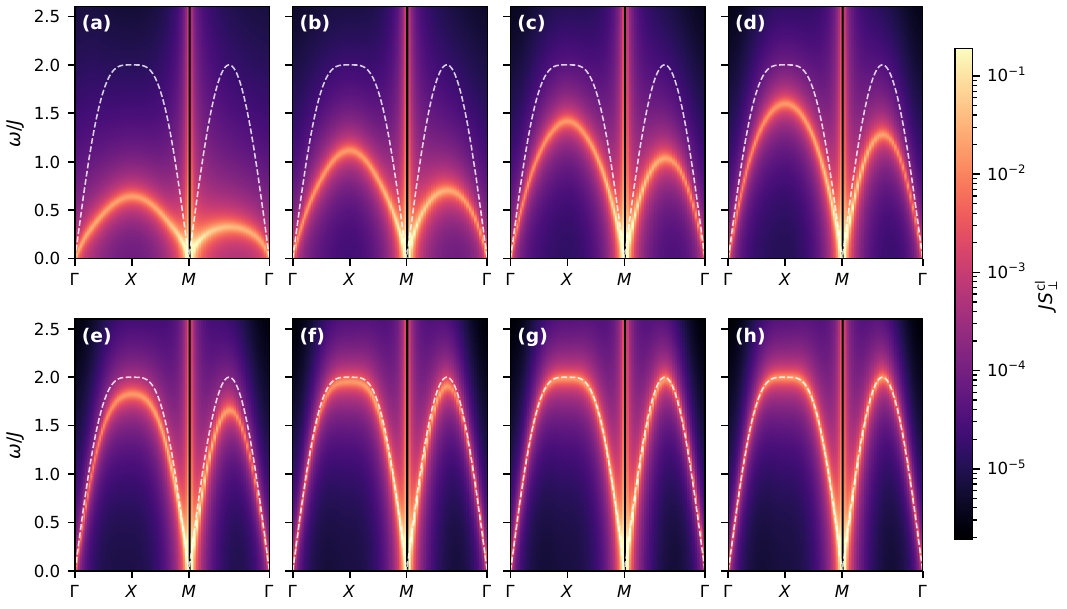}
\caption{Harmonic transverse AVP spectra of the square-lattice N\'eel state for $U/t_{\rm nn}=2,3,4,5,8,16,32,64$ in panels (a)--(h), respectively. The color scale shows the classical transverse power $JS_\perp^{\rm cl}$ for a harmonic ensemble at $T/J=10^{-3}$, with display width $\eta_{\rm b}/J=0.03$. White dashed curves show the leading Heisenberg dispersion, Eq.~\eqref{eq:square-heisenberg-dispersion}.}
\label{fig:sdw-spectrum-u}
\end{figure*}

\subsection{Spin dynamics from the constrained energy}
\label{subsec:spin-dynamics}

The local spin commutators determine the reversible tensor in Eq.~\eqref{eq:avp-order-parameter-dynamics}~\cite{Chern2018,Yang2026b}. In terms of the conjugate field $\mathbf b_i=-\partial F/\partial\mathbf m_i$, the conservative equation of motion is
\begin{equation}
\label{eq:sdw-precession}
\dot{\mathbf m}_i=\mathbf m_i\times\mathbf b_i
=-\mathbf m_i\times\frac{\partial F}{\partial\mathbf m_i}.
\end{equation}
The torque is transverse to $\mathbf m_i$ and preserves its magnitude during precession. In Eq.~\eqref{eq:avp-linearized-dynamics}, the linearized torque is the cross product of the reference moment and the first-order field. For N\'eel order the transverse spin channels are closed at linear order, so the transverse curvature found above fully determines the torque. For noncollinear order, transverse motion can be accompanied by a readjustment of the charge and moment magnitudes. The curvature entering precession then includes that relaxation, as discussed below for the $120^\circ$ state.

For the collinear N\'eel state, the static transverse kernel is diagonal in momentum, so a transverse deformation generates a restoring field at the same momentum. In the torque, this field is multiplied by the staggered reference moment. The factor $(-1)^{x_i+y_i}$ shifts the momentum by $\bm Q$, coupling the precession of components at $\mathbf q$ and $\mathbf q+\bm Q$. One such pair obeys
\begin{equation}
\label{eq:neel-avp-linearized-precession}
\begin{aligned}
\frac{d\,\delta m^x_{\mathbf q}}{dt}
&=m_sK_\perp(\mathbf q+\bm Q)\,\delta m^y_{\mathbf q+\bm Q},\\
\frac{d\,\delta m^y_{\mathbf q+\bm Q}}{dt}
&=-m_sK_\perp(\mathbf q)\,\delta m^x_{\mathbf q}.
\end{aligned}
\end{equation}
The resulting frequency is
\begin{equation}
\label{eq:neel-avp-dispersion}
\omega_{\rm AVP}(\mathbf q)=m_s\sqrt{K_\perp(\mathbf q)K_\perp(\mathbf q+\bm Q)}.
\end{equation}
The dispersion thus depends on the stiffness at two momenta related by the ordering wavevector. The zero of $K_\perp$ at $\bm Q$, associated with a global rotation of the ordered state, gives the gapless N\'eel mode.

Figure~\ref{fig:sdw-spectrum-u} shows how these modes appear in the transverse spin spectrum along $\Gamma$--$X$--$M$--$\Gamma$ for $U/t_{\rm nn}=2$--$64$. The panels place the frequencies on the exchange scale $J=4t_{\rm nn}^2/U$ so that the evolution of the dispersion can be compared across couplings. We obtain the intensities from transverse spin correlations under harmonic precession, starting from fluctuations sampled from the quadratic functional. The small sampling temperature sets the fluctuation amplitude, and the electronic reference remains at zero temperature. The dispersing intensity ridges trace the frequencies in Eq.~\eqref{eq:neel-avp-dispersion}.

\subsection{Square-lattice N\'eel spectrum and the Heisenberg limit}
\label{subsec:neel-modes}

The white dashed curves in Fig.~\ref{fig:sdw-spectrum-u} show the leading Heisenberg spin-wave dispersion. At large $U/t_{\rm nn}$, virtual hopping in the half-filled Hubbard model gives the nearest-neighbor Heisenberg Hamiltonian~\cite{MacDonald1988,Delannoy2005},
\begin{equation}
\label{eq:square-heisenberg-hamiltonian}
\hat{\mathcal H}_{\rm H}=J\sum_{\langle ij\rangle}\hat{\mathbf S}_i\cdot\hat{\mathbf S}_j,
\qquad J=\frac{4t_{\rm nn}^2}{U}.
\end{equation}
The Heisenberg equation of motion is $\dot{\hat{\mathbf S}}_i=i[\hat{\mathcal H}_{\rm H},\hat{\mathbf S}_i]=-J\hat{\mathbf S}_i\times\sum_{j\in\mathcal N(i)}\hat{\mathbf S}_j$. Replacing the spin operators by fixed-length classical vectors gives the Landau--Lifshitz equation. As in the AVP linearization, the staggered reference $\mathbf S_i^{(0)}=S(-1)^{x_i+y_i}\hat{\mathbf z}$ couples transverse components at $\mathbf q$ and $\mathbf q+\bm Q$. The exchange sum contains the square-lattice form factor of Eq.~\eqref{eq:square-lattice-form-factor}, $\gamma_{\mathbf q}=(\cos q_x+\cos q_y)/2$. Since $\gamma_{\mathbf q+\bm Q}=-\gamma_{\mathbf q}$, linearization in momentum space gives
\begin{equation}
\label{eq:square-heisenberg-linearized-ll}
\begin{aligned}
\frac{d\,\delta S^x_{\mathbf q}}{dt}
&=4JS(1-\gamma_{\mathbf q})\,\delta S^y_{\mathbf q+\bm Q},\\
\frac{d\,\delta S^y_{\mathbf q+\bm Q}}{dt}
&=-4JS(1+\gamma_{\mathbf q})\,\delta S^x_{\mathbf q}.
\end{aligned}
\end{equation}
The two exchange factors give a frequency $4JS\sqrt{1-\gamma_{\mathbf q}^2}$. For $S=1/2$, the leading dispersion is therefore
\begin{equation}
\label{eq:square-heisenberg-dispersion}
\omega_{\rm H}(\mathbf q)=2J\sqrt{1-\gamma_{\mathbf q}^2}.
\end{equation}
The same dispersion follows from the quadratic Holstein--Primakoff Hamiltonian~\cite{HolsteinPrimakoff1940,Auerbach1994}.

\begin{figure}[t]
\centering
\includegraphics[width=0.96\columnwidth]{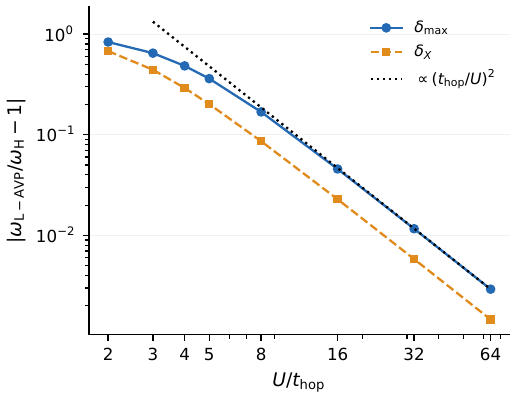}
\caption{Relative departure of the AVP frequencies from the leading Heisenberg dispersion. The departure at $X$ is $\delta_X$, and $\delta_{\max}$ is the maximum over the $64\times64$ momentum mesh with $\Gamma$ and $\bm Q$ excluded. The dotted line is a $(t_{\rm nn}/U)^2$ guide normalized at $U/t_{\rm nn}=64$.}
\label{fig:sdw-heisenberg-comparison}
\end{figure}

The constrained electronic calculation recovers these exchange factors directly. Expanding Eq.~\eqref{eq:neel-spin-curvatures} at large $U/t_{\rm nn}$ gives $K_\perp(\mathbf q)=4J(1+\gamma_{\mathbf q})+O(t_{\rm nn}^4/U^3)$, while $m_s$ approaches $1/2$. In this limit, the coefficients of the two AVP precession equations, Eq.~\eqref{eq:neel-avp-linearized-precession}, reduce to those of the Heisenberg equations. The expansion of the electronic response is given in Appendix~\ref{app:neel-response}. The corresponding evolution of the spin-wave branch is visible in Fig.~\ref{fig:sdw-spectrum-u}. At $U/t_{\rm nn}=2$--$5$, the AVP branches lie appreciably below the dashed curves, with a departure that varies along the momentum path. As $U/t_{\rm nn}$ increases, the branches approach the Heisenberg dispersion with the exchange fixed at $4t_{\rm nn}^2/U$. The approach is particularly clear near $X$, where $\gamma_X=0$ and the Heisenberg frequency in units of $J$ is $2$.

We quantify the departure at $X$ by $\delta_X=|\omega_{\rm AVP}(X)/\omega_{\rm H}(X)-1|$. We also evaluate $\delta_{\max}$, the maximum of the same relative difference over the momentum mesh away from the exact zeros of $\omega_{\rm H}$. Figure~\ref{fig:sdw-heisenberg-comparison} shows that both measures are consistent with $(t_{\rm nn}/U)^2$ scaling at large $U/t_{\rm nn}$. For example, $\delta_{\max}$ decreases from approximately $4.6\%$ at $U/t_{\rm nn}=16$ to $1.2\%$ at $U/t_{\rm nn}=32$. This scaling is consistent with the first relative corrections to the leading exchange scale in the square-lattice Hubbard model~\cite{MacDonald1988,Delannoy2005}.

\begin{figure*}[t]
\centering
\includegraphics[width=0.97\textwidth]{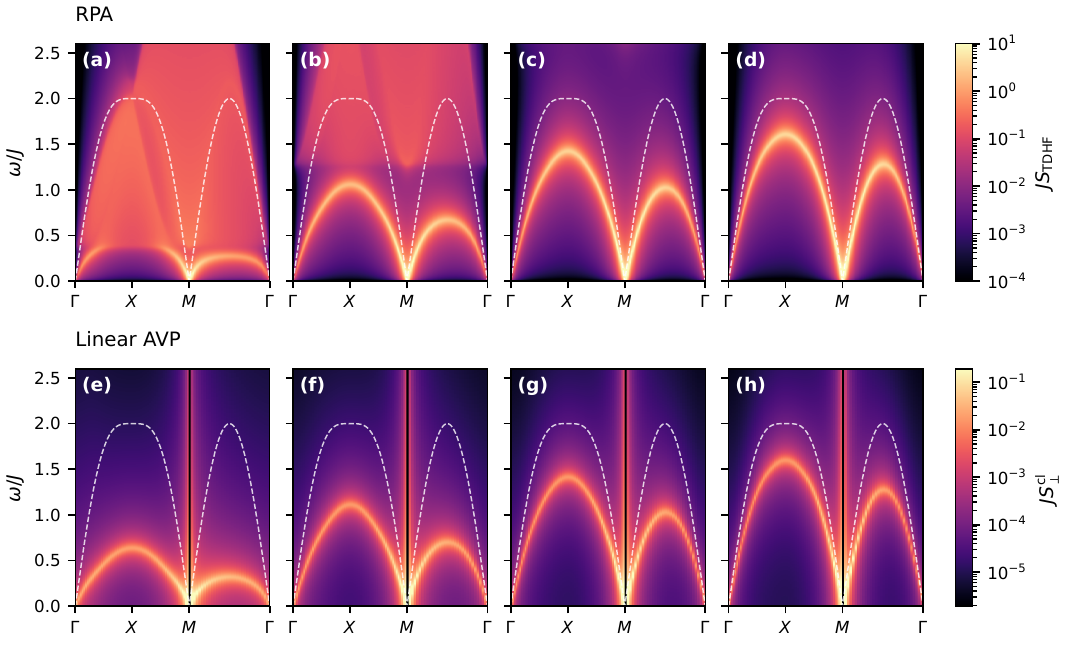}
\caption{Square-lattice N\'eel spectra from RPA (top) and linear AVP (bottom), for $U/t_{\rm nn}=2,3,4,5$ from left to right. The dashed curves show the leading Heisenberg dispersion. The upper row shows the zero-temperature quantum spin trace $JS$, and the lower row shows the classical transverse power $JS_\perp^{\rm cl}$. Both use a display width $\eta_{\rm b}/J=0.03$.}
\label{fig:sdw-square-rpa}
\end{figure*}

\subsection{Comparison with RPA on the square lattice}
\label{subsec:rpa-comparison}

The finite-$U$ departures from the Heisenberg dispersion motivate a comparison with the electronic dynamics of the same N\'eel state. In AVP, the spin-wave frequencies follow from precession in the fields derived from the static constrained energy. We now ask how closely these frequencies follow the collective poles of the frequency-dependent electronic response. We calculate that response within the random-phase approximation (RPA), starting from the linearized equations of time-dependent Hartree--Fock (TDHF)~\cite{Thouless1960,Thouless1961,Schrieffer1989,Singh1990b}.

Restricting the time-dependent variational principle (TDVP) to Slater determinants gives TDHF. The occupied orbitals evolve under the one-particle Hamiltonian generated by the instantaneous density matrix. In the presence of an external probe $\delta H_{\rm ext}(t)$, this evolution is governed by
\begin{equation}
\label{eq:sdw-tdhf}
i\dot G=[H_{\rm HF}[G]+\delta H_{\rm ext}(t),G].
\end{equation}
The probe changes the orbitals and hence the density matrix. That change modifies the HF potential, which in turn acts on the orbitals. To retain this feedback in linear response, we write $G=G_0+\delta G$ about the stationary N\'eel reference, with $H_0=H_{\rm HF}[G_0]$ and $[H_0,G_0]=0$. Keeping terms of first order in the probe and $\delta G$ gives
\begin{equation}
\label{eq:sdw-linearized-tdhf}
i\,\delta\dot G=[H_0,\delta G]+[\delta H_{\rm HF}+\delta H_{\rm ext},G_0],
\end{equation}
where $\delta H_{\rm HF}=\mathcal V_{\rm HF}[\delta G]$ is the induced potential in Eq.~\eqref{eq:mf-avp-perturbation-hamiltonian}.

The orbital response follows by taking matrix elements of Eq.~\eqref{eq:sdw-linearized-tdhf} in the eigenbasis of $H_0$. At complex frequency $z$, let $\delta H(z)=\delta H_{\rm ext}(z)+\delta H_{\rm HF}(z)$ denote the total perturbation. For an occupied orbital $|a\rangle$ and an empty orbital $|b\rangle$, the linearized equation gives
\begin{equation}
\label{eq:sdw-tdhf-orbital-response}
\langle b|\delta G(z)|a\rangle
=
\frac{\langle b|\delta H(z)|a\rangle}
     {z-(\epsilon_b-\epsilon_a)}.
\end{equation}
For the reverse matrix element $\langle a|\delta G(z)|b\rangle$, the denominator is $z+(\epsilon_b-\epsilon_a)$ and the numerator is $-\langle a|\delta H(z)|b\rangle$. Both matrix elements are needed to calculate the response of a Hermitian observable. At $z=0$, they reduce to the static orbital response in Eq.~\eqref{eq:mf-avp-orbital-response}. At finite frequency, the denominators retain the energy of each particle--hole transition.

The particle--hole symmetry used in Sec.~\ref{subsec:sdw-kernel} also decouples the charge and spin channels at finite frequency. We therefore take a spin probe $\delta H_{\rm ext}(z)=\sum_{j,\beta}\delta v_{{\rm ext},j}^{\beta}(z)A_j^\beta$, with $\beta=x,y,z$. In this subsection, $\delta\bm\phi$ collects the spin variations $\delta\phi_i^\alpha(z)=\delta m_i^\alpha(z)=\mathrm{Tr}[A_i^\alpha\delta G(z)]$, and $\bm\chi_0$ acts in those spin channels. First consider a specified total potential $\delta H(z)=\sum_{j,\beta}v_j^\beta(z)A_j^\beta$. Substituting this potential into the two orbital matrix elements and taking the trace with $A_i^\alpha$ gives $\delta\bm\phi=\bm\chi_0\bm v$, where
\begin{equation}
\label{eq:sdw-bare-retarded-response}
(\chi_0)_{ij}^{\alpha\beta}(z)
={}\sum_{\substack{a\in\mathrm{occ}\\b\in\mathrm{emp}}}
\biggl[
\frac{\langle a|A_i^\alpha|b\rangle
      \langle b|A_j^\beta|a\rangle}
     {z-(\epsilon_b-\epsilon_a)}
\quad-\frac{\langle b|A_i^\alpha|a\rangle
        \langle a|A_j^\beta|b\rangle}
       {z+(\epsilon_b-\epsilon_a)}
\biggr].
\end{equation}
In each term, the matrix element of $A_j^\beta$ describes how the field in channel $(j,\beta)$ drives the transition. The matrix element of $A_i^\alpha$ gives that transition's contribution to the observable in channel $(i,\alpha)$. This is the frequency-dependent extension of the bare susceptibility in Eq.~\eqref{eq:mf-avp-bare-susceptibility}. At $z=0$, the two terms sum to the projection of the static orbital response onto the retained observables. In momentum space, $\bm\chi_0(\mathbf q,z)$ retains the two sublattice components of the N\'eel state, or equivalently the components at $\mathbf q$ and $\mathbf q+\bm Q$ in the original Brillouin zone.

In TDHF the induced potential has the same feedback as in the static calculation, with coefficients $\bm W\delta\bm\phi$ and $\bm W=\bm W_s$ for the spin channels of Eq.~\eqref{eq:sdw-spin-perturbation}. The applied probe plays the role of the constraining field, and the orbitals now respond at the probe frequency. The resulting self-consistency equation is
\begin{equation}
\label{eq:sdw-rpa-self-consistency}
\delta\bm\phi
=
\bm\chi_0\bigl(\delta\bm v_{\rm ext}+\bm W\delta\bm\phi\bigr).
\end{equation}
The RPA susceptibility is the response to the applied probe, defined by $\delta\bm\phi(\mathbf q,z)=\bm\chi_{\rm RPA}(\mathbf q,z)\delta\bm v_{\rm ext}(\mathbf q,z)$. Moving the induced-field term in Eq.~\eqref{eq:sdw-rpa-self-consistency} to the left and solving for $\delta\bm\phi$ gives
\begin{equation}
\label{eq:sdw-rpa-response}
\bm\chi_{\rm RPA}(\mathbf q,z)=
[\mathbf 1-\bm\chi_0(\mathbf q,z)\bm W]^{-1}
\bm\chi_0(\mathbf q,z).
\end{equation}
The RPA expression is therefore the solution of the linearized TDHF equations for the response to the external field. The equivalence uses the same ordered HF reference for the particle--hole transitions and the same interaction vertex $\bm W$ for their self-consistent feedback.

The diagrammatic construction sums this feedback term by term~\cite{Thouless1961,Schrieffer1989,Singh1990b}. In this language, $\bm\chi_0$ is a particle--hole bubble built from propagators of the ordered HF state, with a spin operator at each external vertex for the response considered here. Iterating Eq.~\eqref{eq:sdw-rpa-self-consistency} gives
\[
\bm\chi_{\rm RPA}
=
\bm\chi_0+\bm\chi_0\bm W\bm\chi_0
+\bm\chi_0\bm W\bm\chi_0\bm W\bm\chi_0+\cdots .
\]
The first term is the response directly driven by the probe. In the second term, that response generates an HF field through $\bm W$, and the field drives a further response through another factor of $\bm\chi_0$. Repeating this step produces successive terms of the series. In the transverse spin channel, the same series can be drawn as a ladder of repeated scattering between the particle and hole of a spin-flip excitation.

A collective spin wave occurs when this feedback can sustain a fluctuation with the probe set to zero. Equation~\eqref{eq:sdw-rpa-self-consistency} then has a nonzero solution when $\mathbf 1-\bm\chi_0(\mathbf q,z)\bm W$ becomes singular. A pole below the particle--hole continuum describes a collective oscillation separated in energy from the interband transitions at that momentum. Within the continuum, transitions at the same frequency give $\bm\chi_0$ an imaginary part, and coupling to them can broaden the collective feature. We evaluate the retarded spectra at $z=\omega+i\eta_{\rm b}$, where $\eta_{\rm b}$ sets the display broadening.

Taking $z\to 0$ in Eq.~\eqref{eq:sdw-rpa-response} recovers the static susceptibility of Eq.~\eqref{eq:mf-avp-channel-static-response} in the spin channels. Wherever the inverse exists, $\bm\chi_{\rm RPA}^{-1}(\mathbf q,0)=-\bm K_s(\mathbf q)$, with the same spin Hessian as in Eq.~\eqref{eq:sdw-spin-expansion}. At the N\'eel ordering vector, the vanishing transverse curvature associated with a global spin rotation corresponds to a zero-frequency collective mode of the electronic response. Away from that point, comparing the dispersions tests how well the precession generated by the static constrained energy reproduces the finite-frequency poles. Appendix~\ref{app:harmonic-rpa} gives the response and spectral conventions in more detail.

Figure~\ref{fig:sdw-square-rpa} shows the RPA spectra in the upper row and the AVP spectra in the lower row, with $U/t_{\rm nn}=2,3,4,5$ from left to right. Both rows use the same frequency units and the same Heisenberg reference, shown by the white dashed curves. The intensities use separate color scales because RPA shows the zero-temperature quantum spin trace, while AVP shows the classical transverse power from the harmonic ensemble. We compare the frequencies traced by the dispersing ridges and use the RPA spectra to identify the frequency range where the collective branch overlaps the electronic spectral weight.

At $U/t_{\rm nn}=2$, substantial particle--hole weight lies in the frequency range of the spin excitations. The low-energy RPA ridge is less clearly separated from this weight, and its dispersion differs from the AVP branch, particularly around $X$. At $U/t_{\rm nn}=3$, a more distinct RPA branch emerges below the broad electronic weight and follows the AVP dispersion more closely. By $U/t_{\rm nn}=4$ and $5$, the principal branches agree well along the momentum path. Both exhibit a substantial downward shift from the Heisenberg result, visible near $X$ and along $M$--$\Gamma$. The agreement thus extends to finite-coupling changes in the dispersion at interaction strengths where the leading Heisenberg model still overestimates the mode frequencies.

Across this range of couplings, the agreement improves as the collective branch becomes better separated from the particle--hole continuum. In this regime, the static constrained curvature retains the effects of the reconstructed HF bands on the restoring fields, and precession captures much of the resulting dispersion. The common HF reference lets us compare the dynamical descriptions at a fixed ordered electronic structure. The use of adiabatic electronic forces to obtain spin-wave dispersions is closely related to first-principles adiabatic spin dynamics~\cite{Antropov1995,Halilov1998,Niu1999}.

\begin{figure*}[t]
\centering
\includegraphics[width=0.96\textwidth]{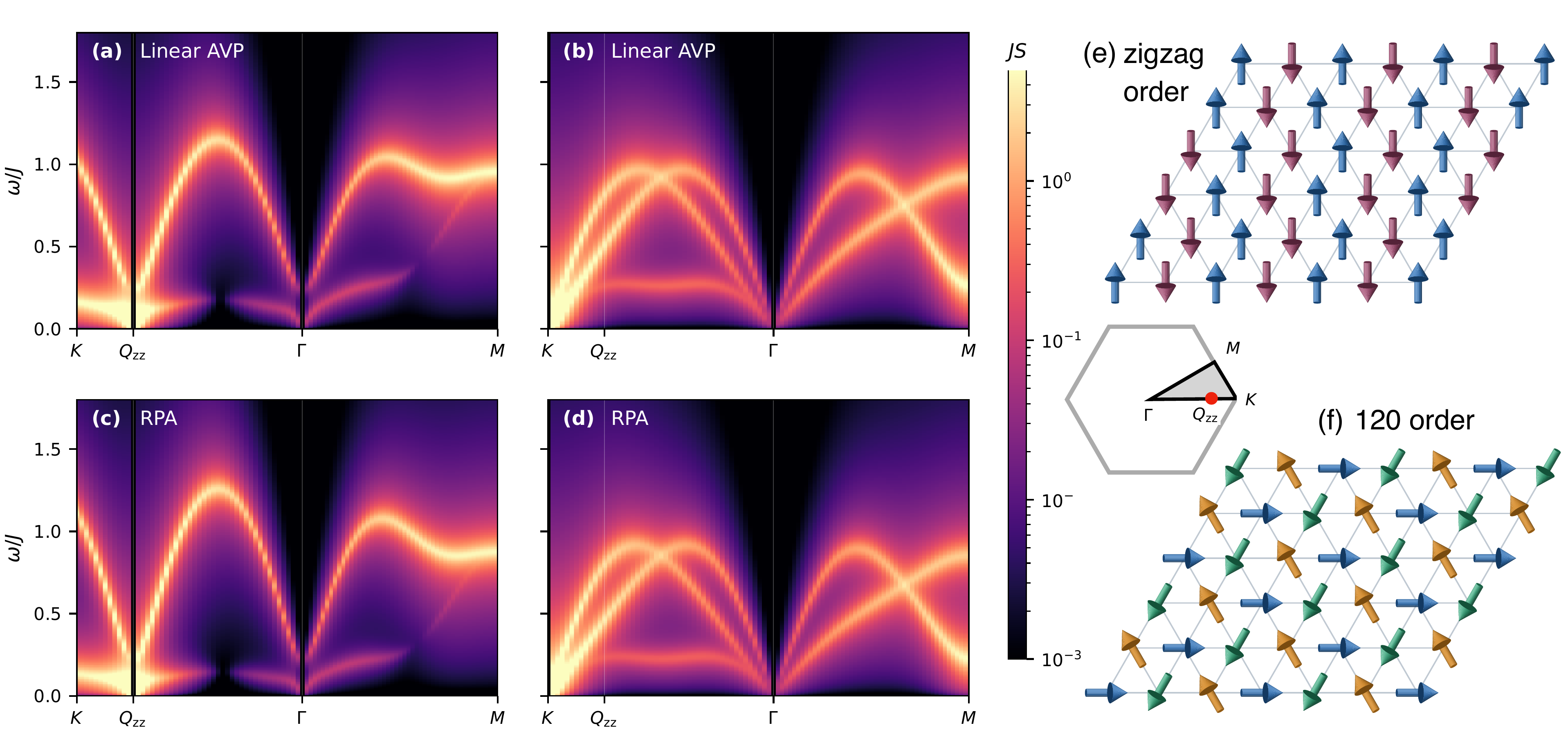}
\caption{Spin order and excitation spectra on the triangular lattice. Panels (a) and (c) show the spectra of the zigzag state at $U/t_{\rm nn}=5.8$, and panels (b) and (d) show those of the $120^\circ$ state at $U/t_{\rm nn}=7.33$. The upper spectra are from linear AVP and the lower spectra from RPA. Panels (e) and (f) show the zigzag and $120^\circ$ spin configurations, respectively. The Brillouin-zone inset marks the path $K$--$\Gamma$--$M$ and the zigzag ordering vector $\bm Q_{\rm zz}$. All spectra share the intensity scale $JS$, with $J=4t_{\rm nn}^2/U$ and display broadening $\eta_{\rm b}/t_{\rm nn}=0.02$.}
\label{fig:sdw-triangular}
\end{figure*}

\subsection{Triangular-lattice zigzag and \texorpdfstring{$120^\circ$}{120-degree} order}
\label{subsec:triangular-modes}

The square-lattice results establish a comparison for a collinear SDW with a two-sublattice magnetic unit cell. The triangular lattice provides a setting with larger magnetic unit cells and geometric frustration, where antiferromagnetic exchange competes on each elementary triangle. For spins of equal length, the nearest-neighbor Heisenberg energy is minimized when the three moments on a triangle sum to zero, giving the coplanar $120^\circ$ arrangement. At finite $U/t_{\rm nn}$, the reconstruction of the electronic bands also shapes the energy of a magnetic texture~\cite{Krishnamurthy1990,Chern2018,Singh2005}. We use two insulating, self-consistent Hartree--Fock states to examine the collective dynamics in this regime. The four-sublattice zigzag state at $U/t_{\rm nn}=5.8$ has a common spin axis, while the three-sublattice $120^\circ$ state at $U/t_{\rm nn}=7.33$ has a different spin axis on each sublattice. Their moment magnitudes are approximately $0.369$ and $0.434$, respectively. The two textures are shown in panels (e) and (f) of Fig.~\ref{fig:sdw-triangular}.

We take primitive vectors $\mathbf a_1=(1,0)$ and $\mathbf a_2=(1/2,\sqrt{3}/2)$ and write site positions as $\mathbf r_i=n_1\mathbf a_1+n_2\mathbf a_2$. In the zigzag state, the moment signs $(+,+,-,-)$ repeat with sublattice index $(2n_1+n_2)\bmod 4$. In the $120^\circ$ state, the spin angle advances by $2\pi/3$ as $2n_1+n_2$ increases by one. In lattice momentum coordinates $q_\mu=\mathbf q\cdot\mathbf a_\mu$, these periodicities give the ordering vectors $\bm Q_{\rm zz}=(\pi,\pi/2)$ and $\mathbf K=(4\pi/3,2\pi/3)$, respectively. The Brillouin-zone inset in Fig.~\ref{fig:sdw-triangular} shows the common path $K$--$\Gamma$--$M$. Since $\bm Q_{\rm zz}=3\mathbf K/4$, the $K$--$\Gamma$ segment passes through the zigzag ordering vector. The same path therefore resolves the low-energy response near the ordering wavevector of each state.

The enlarged magnetic unit cells couple momenta that fold onto the same point of the magnetic Brillouin zone. For zigzag order, the four sublattices give an eight-dimensional one-particle Hamiltonian at each reduced momentum. The collinear reference is invariant under a spin rotation by $\pi$ about the common moment axis. The transverse components are odd under this rotation, while charge and longitudinal spin are even. Consequently, the transverse block suffices to obtain both the AVP angular curvature and the transverse poles of the RPA response. The zigzag spin-wave calculation thus uses the same spin feedback $\bm W_s$ as on the square lattice, with a larger matrix that retains the folded momenta. The RPA spin trace shown in the figures also includes the longitudinal response.

In the coplanar $120^\circ$ state, a spin direction that is transverse on one sublattice has a longitudinal projection on another~\cite{Cote1995,Singh2005}. A rotation can therefore induce changes in the moment magnitudes. The triangular lattice lacks the bipartite particle--hole symmetry of the square lattice, and in-plane spin deformations can also redistribute the local charge. To include both effects, we evaluate the joint susceptibility $\bm\chi_0$ in the folded spinor eigenbasis, retaining the density and three spin components on each of the three sublattices. The charge matrix is $A_i^n=|i\rangle\langle i|\otimes\mathbf 1$. To construct the joint kernel before allowing the charge to relax, we introduce a charge constraining field $b_i^n$ alongside $\mathbf b_i$. Combining the linear changes of the Hartree and exchange potentials from Eq.~\eqref{eq:sdw-hf-energy} with both constraining fields gives the site block of the total perturbation,
\begin{equation}
\label{eq:sdw-perturbation-hamiltonian}
\delta H_i=\left(b_i^n+\frac{U}{2}\delta n_i\right)\mathbf 1
+(\mathbf b_i-2U\delta\mathbf m_i)\cdot\frac{\boldsymbol{\sigma}}{2}.
\end{equation}
For $\delta\bm\phi_i=(\delta n_i,\delta\mathbf m_i)$, the on-site feedback matrix $\bm W$ has the block $\operatorname{diag}(U/2,-2U,-2U,-2U)$. The coupling between charge and spin comes from the off-diagonal blocks of $\bm\chi_0$, which describe how a field in one channel changes the expectation values in the other. Applying Eq.~\eqref{eq:mf-avp-aux-kernel} with the joint matrices gives the charge--spin curvature
\begin{equation}
\label{eq:sdw-kernel}
\bm K=\bm W-\bm\chi_0^{-1}.
\end{equation}
The bare response is inverted on the accessible subspace, which excludes the uniform charge direction at fixed total particle number.

To obtain the energy for a prescribed spin deformation, we minimize the joint quadratic energy $\delta\bm\phi^\dagger\bm K\,\delta\bm\phi/2$ over $\delta\bm n$ at fixed $\delta\mathbf m$. This allows the site densities to adjust until the charge force vanishes on the allowed charge subspace. In terms of the charge and spin blocks of $\bm K$, the induced density and the resulting spin curvature are
\begin{equation}
\label{eq:sdw-charge-relaxation}
\delta\bm n=-\bm K_{nn}^{-1}\bm K_{ns}\delta\mathbf m,
\qquad
\bm K_s=\bm K_{ss}-\bm K_{sn}\bm K_{nn}^{-1}\bm K_{ns}.
\end{equation}
The inverse acts on the stable charge subspace at fixed filling. The second term in $\bm K_s$ accounts for the reduction in the energy cost of a spin deformation when the electrons can redistribute their charge. The resulting $\bm K_s$ is the kernel of the spin functional in Eq.~\eqref{eq:sdw-spin-expansion}.

The precession equation evolves the directions of the ordered moments. To obtain the curvature for these directions, we resolve each spin deformation into a transverse vector and a longitudinal component along the local reference direction $\hat{\mathbf e}_i=\mathbf m_i^{(0)}/|\mathbf m_i^{(0)}|$. The transverse and longitudinal blocks below are those of the charge-relaxed $\bm K_s$. Let $\delta\mathbf m_T$ and $\delta\mathbf m_L$ collect these components over the magnetic unit cell. In the quadratic energy, $\bm K_{LT}$ couples the longitudinal and transverse components, and $\bm K_{LL}$ gives the cost of a longitudinal displacement. At fixed $\delta\mathbf m_T$, minimizing over the longitudinal components gives
\[
\delta\mathbf m_L=-\bm K_{LL}^{-1}\bm K_{LT}\,\delta\mathbf m_T.
\]
Substitution into the quadratic energy yields the angular curvature
\begin{equation}
\label{eq:sdw-angular-kernel}
\bm K_{\rm ang}=\bm K_{TT}-\bm K_{TL}\bm K_{LL}^{-1}\bm K_{LT},
\end{equation}
where the inverse acts on the stable longitudinal subspace. The second term gives the reduction in the energy cost of a rotation when the moment magnitudes can adjust. This static relaxation determines the energy for the transverse variables that enter the precession equation.

At reduced momentum $\mathbf k$, the linearized precession then takes the form
\begin{equation}
-i\omega\,\delta\mathbf m_{\ell,T}(\mathbf k)
=-\mathbf m_\ell^{(0)}\times
\bigl[\bm K_{\rm ang}(\mathbf k)\delta\mathbf m_T(\mathbf k)\bigr]_\ell ,
\end{equation}
Here $\ell$ labels the sublattice, and the energy gradient in brackets lies in the plane perpendicular to $\mathbf m_\ell^{(0)}$. For zigzag order, $\bm K_{\rm ang}$ is the transverse block directly. For $120^\circ$ order, we also reconstruct the induced longitudinal deformation when calculating the physical-spin matrix elements. Section~\ref{app:triangular-response} gives the response matrices and the details of the relaxation.

The RPA calculation for $120^\circ$ order uses the same three-sublattice reference and the same feedback matrix, with all 12 charge and spin channels retained in the frequency-dependent response of Eq.~\eqref{eq:sdw-rpa-response}. The probe couples to the physical spins, and the spin spectrum is extracted after solving the coupled response. Charge redistribution therefore contributes to both spectra. In AVP it enters the static curvature that determines the precession, while in RPA the charge response is evaluated at the probe frequency.

\begin{figure}[t]
\centering
\includegraphics[width=0.95\columnwidth]{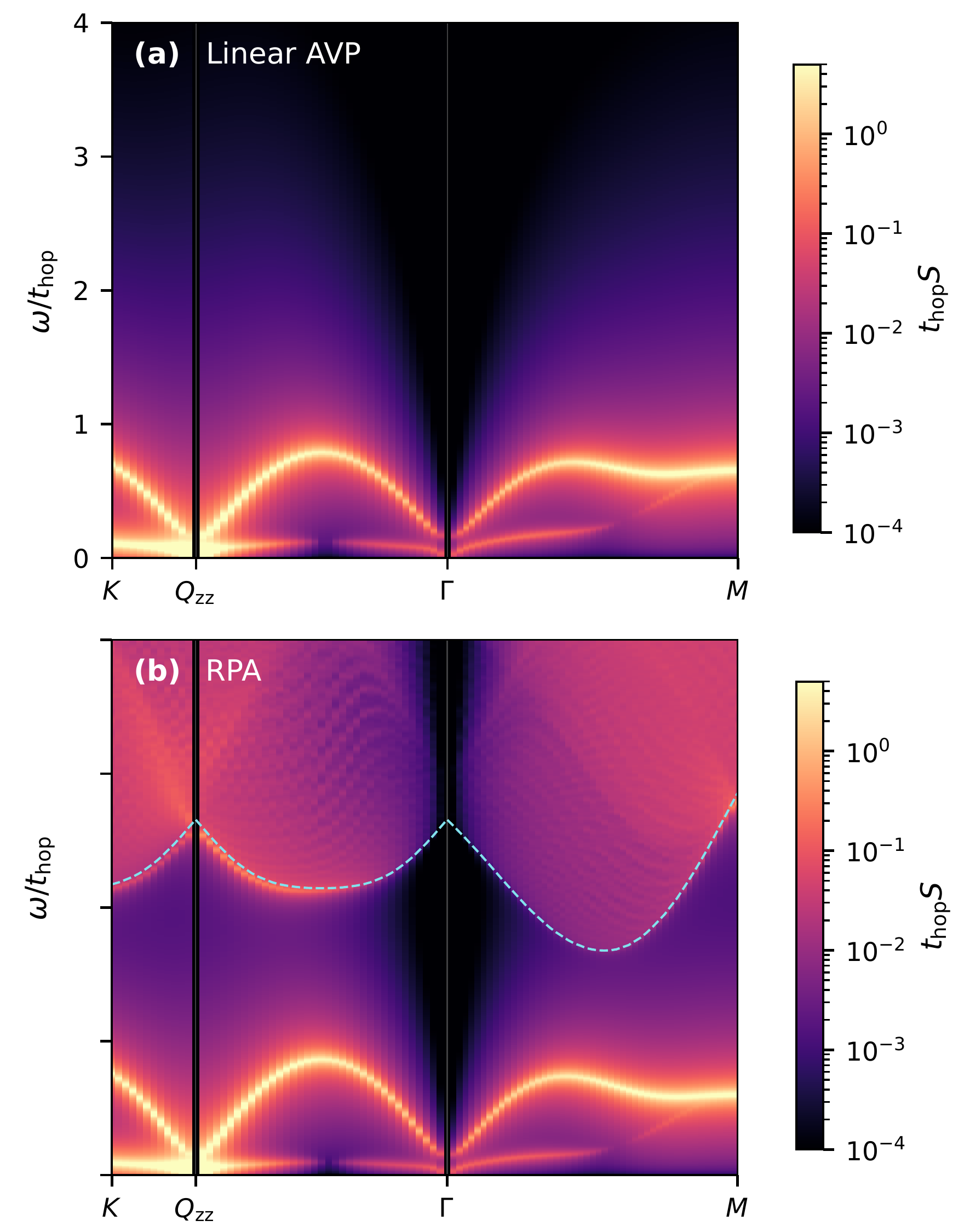}
\caption{Wide-frequency spectra of the zigzag state at $U/t_{\rm nn}=5.8$ from (a) linear AVP and (b) RPA, shown as a function of $\omega/t_{\rm nn}$ with a common intensity scale $t_{\rm nn}S$. The cyan dashed curve marks the lowest bare occupied-to-empty particle--hole transition energy at each momentum.}
\label{fig:sdw-zigzag-continuum}
\end{figure}

Panels (a)--(d) of Fig.~\ref{fig:sdw-triangular} compare the AVP and RPA spectra about the same ordered references. Both are obtained from the retarded response of the physical spins, with a common intensity scale for comparing spectral weights as well as frequencies. For zigzag order, panels (a) and (c) show close agreement for the dominant branch along the path, including its softening on approaching $\bm Q_{\rm zz}$ and its return to higher frequencies on either side of that momentum.

For $120^\circ$ order, panels (b) and (d) show the low-energy branch near $K$ and several dispersing branches along the rest of the path. The AVP reproduces the principal branches, with visible differences in their frequencies and relative weights. The softening near $\bm Q_{\rm zz}$ and $K$ is consistent with the global spin rotations of the respective ordered textures. The exact ordering momenta associated with these singular rotations are omitted from the plots. At $\Gamma$, the physical-spin probe couples to the conserved total spin, so its response has no finite-frequency weight.

Figure~\ref{fig:sdw-zigzag-continuum} follows the zigzag spectrum into the frequency range of electronic excitations. The cyan curve marks the minimum energy for an occupied-to-empty transition carrying the specified momentum in the Hartree--Fock bands. Above this threshold, the frequency-dependent electronic response in RPA produces a broad region of spectral weight. The weak high-frequency intensity in the harmonic AVP spectrum comes from the display broadening of its collective poles. The main zigzag branches lie well below the particle--hole threshold, in the range where their dispersions agree closely. The wide-frequency comparison thus identifies both the collective excitations captured by the angular dynamics and the frequency range where the electronic response supplies additional spectral weight. For this ordered state, that separation persists at intermediate coupling.

\section{Nonlinear spin energy and thermal spectra}
\label{sec:thermal-spectra}

The SDW kernel of Sec.~\ref{sec:sdw-modes} gives the energy cost of changing both the magnitudes and directions of the ordered moments. It determines the response to infinitesimal deformations. At finite temperature, spin waves evolve in the presence of other fluctuations, and the nonlinear terms in the same constrained energy can change their frequencies and line shapes. We first develop the expansion with both types of deformation and then specialize to fixed-length thermal spin dynamics in the square-lattice N\'eel state.

Constructing an angular Hamiltonian from constrained electronic energies and torques is analogous to extracting effective spin Hamiltonians from constrained density-functional calculations~\cite{Drautz2004,Drautz2005,Jacobsson2022}. Perturbation theory about a specified ordered reference gives a more systematic low-amplitude construction. The microscopic response fixes the full harmonic curvature within HF before any fitting, and the nonlinear correction is organized by its order in the angular deviations. The fit supplies the leading quartic terms within a chosen set of spatial couplings. This anchors the small-angle energy to the calculated response while allowing a practical real-space truncation of the fourth-order interactions.

\subsection{Coupled amplitude and orientational fluctuations}
\label{subsec:nonlinear-amplitude-orientation}

At each site, let $m_{0i}=|\mathbf m_i^{(0)}|$ and $\hat{\mathbf e}_i=\mathbf m_i^{(0)}/m_{0i}$ be the reference length and direction. For a small deformation, we write $\mathbf m_i=(m_{0i}+\ell_i)\hat{\mathbf n}_i$, where $\ell_i$ is the change in length and $\hat{\mathbf n}_i$ is a unit vector. We use the local tangent coordinate $\boldsymbol{\pi}_i=m_{0i}[\hat{\mathbf n}_i-(\hat{\mathbf n}_i\cdot\hat{\mathbf e}_i)\hat{\mathbf e}_i]$ to describe the direction near $\hat{\mathbf e}_i$. To first order, $\delta\mathbf m_i=\ell_i\hat{\mathbf e}_i+\boldsymbol{\pi}_i$. At higher orders, a rotation also changes the projection along the reference axis at fixed length. For example, at $\ell_i=0$ that projection changes by $-|\boldsymbol{\pi}_i|^2/(2m_{0i})$ to leading order.

Collecting the length and tangent components into $\bm\ell$ and $\bm\pi$, the constrained spin energy through fourth order has the form
\begin{equation}
\label{eq:sdw-nonlinear-amplitude-expansion}
\begin{aligned}
F[\mathbf m]
={}& F_0 + \tfrac12\bm\ell^{\mathsf T}\bm K_{LL}\bm\ell
   +\bm\ell^{\mathsf T}\bm K_{LT}\bm\pi
   +\tfrac12\bm\pi^{\mathsf T}\bm K_{TT}\bm\pi\\
&+F^{(3)}(\bm\ell,\bm\pi)+F^{(4)}(\bm\ell,\bm\pi)
  +O(\|(\bm\ell,\bm\pi)\|^5), 
\end{aligned}
\end{equation}
The constant $F_0$ is the energy of the chosen magnetic reference, where the linear term vanishes. The quadratic blocks are the projections of the Hessian $\bm K_s$ in Eq.~\eqref{eq:sdw-spin-expansion}, including the static charge relaxation when applicable. Since the coordinate change is linear to first order, these blocks are the same as in the Cartesian expansion. The higher-order terms are homogeneous polynomials. Explicitly, $F^{(n)}=\sum_{a_1\ldots a_n}\Gamma^{(n)}_{a_1\ldots a_n}u_{a_1}\cdots u_{a_n}/n!$, where $\bm u=(\bm\ell,\bm\pi)$ and each index labels a site and a local component. The tensors include both the electronic response and the nonlinear transformation from Cartesian moments to length and direction. Directly determining the quartic tensor requires the constraining fields through third order. Section~\ref{app:nonlinear-response} describes the source inversion that gives the Cartesian coefficients.

The symmetries of the ordered reference constrain which blocks and vertices can be nonzero. The different local axes in a noncollinear state can allow a nonzero $\bm K_{LT}$ already in the harmonic energy. For example, the exchange energy of two coplanar moments depends on the product of their lengths times the cosine of their relative angle. At a reference angle of $120^\circ$, the derivative of the cosine is nonzero, so a change of length on one site can change the torque on the other. In the coplanar state, reflection through the spin plane leaves the reference invariant and is a symmetry of the spin energy by global spin rotation and time reversal. The in-plane rotations and length fluctuations are even under this symmetry and can mix at harmonic order. The out-of-plane rotations are odd and separate at this order. Reflection symmetry also allows cubic terms in the in-plane angles, subject to the other symmetries of the texture.

If the lengths are allowed to adjust statically at fixed angles, the harmonic minimum is $\bm\ell_*=-\bm K_{LL}^{-1}\bm K_{LT}\bm\pi$, with the inverse restricted to the stable longitudinal subspace. Substituting it into the energy gives the angular kernel in Eq.~\eqref{eq:sdw-angular-kernel}, as used for the triangular $120^\circ$ state. At higher orders the amplitude minimum changes with the angular configuration, which renormalizes the nonlinear angular terms as described in Sec.~\ref{app:nonlinear-response}.

For a collinear reference, a global rotation by $\pi$ about the common spin axis sends $\bm\pi$ to $-\bm\pi$ and leaves $\bm\ell$ invariant. Thus $\bm K_{LT}=0$, and the transverse kernel alone determines the square-lattice N\'eel spin-wave branch. Section~\ref{subsec:sdw-kernel} also gives the separate longitudinal curvature. The even parity in $\bm\pi$ permits cubic terms with three length deviations or with one length and two angular deviations. At fourth order the allowed sectors contain zero, two, or four angular factors. In particular, the mixed cubic term has the form $\bm\ell^{\mathsf T}\bm g(\bm\pi)$, where $\bm g$ is quadratic in the angular fluctuations. On the stable longitudinal subspace, minimizing over $\bm\ell$ at fixed directions gives
\begin{equation}
\label{eq:sdw-collinear-optimal-length}
\bm\ell_*=-\bm K_{LL}^{-1}\bm g(\bm\pi)+O(\|\bm\pi\|^4).
\end{equation}
The optimal length change is thus second order in the angular deformation. Inserting it into the longitudinal quadratic energy and the mixed cubic term gives the energy change from length relaxation,
\begin{equation}
\label{eq:sdw-collinear-amplitude-relaxation}
F(\bm\ell_*,\bm\pi)-F(\bm 0,\bm\pi)
=-\tfrac12\bm g(\bm\pi)^{\mathsf T}\bm K_{LL}^{-1}\bm g(\bm\pi)+O(\|\bm\pi\|^6).
\end{equation}
Length relaxation can therefore contribute to the collinear angular energy starting at fourth order. The conservative precession law in Eq.~\eqref{eq:sdw-precession} preserves each moment length. For the nonlinear simulations below we prescribe those lengths at their reference values and fit the quartic energy on that manifold.

\subsection{Quartic angular energy of the N\'eel state}
\label{subsec:effective-spin-hamiltonian}

We illustrate the fixed-length angular expansion for the square-lattice N\'eel state at $U/t_{\rm nn}=4$. We set $\ell_i=0$ and $m_{0i}=m_s$, where $m_s$ is the self-consistent moment of the zero-temperature HF reference. The fitting textures also have uniform local charge $n_i=1$. In this restriction, $\boldsymbol{\pi}_i$ is simply $\mathbf m_i^\perp=(m_i^x,m_i^y)$, and $m_i^z=\epsilon_i\sqrt{m_s^2-|\mathbf m_i^\perp|^2}$ with $\epsilon_i=(-1)^{x_i+y_i}$. The quartic energy is the leading angular correction by the collinear symmetry. It includes the geometrical change in $m_i^z$ associated with canting at fixed length.

We define the local N\'eel direction $\hat{\mathbf N}_i=\epsilon_i\mathbf m_i/m_s$, which equals $\hat{\mathbf z}$ on both sublattices in the reference state. The dimensionless bond distortion measures the relative rotation of these directions,
\begin{equation}
\label{eq:nonlinear-bond-distortion}
	D_{ij}=1-\hat{\mathbf N}_i\cdot\hat{\mathbf N}_j =\tfrac12|\hat{\mathbf N}_i-\hat{\mathbf N}_j|^2.
\end{equation}
At fixed moment length the complete set of these distortions determines all mutual spin scalar products. Two configurations with the same scalar products are related by a common orthogonal transformation in spin space. The zero-field Hubbard energy is invariant under global spin rotations and under time reversal, which together include reflections in spin space. The orientational energy can therefore be expressed entirely in terms of the $D_{ij}$. This symmetry argument uses all site pairs. The choice of which bond products to retain in the fit is a separate spatial approximation.

Near the N\'eel state, $D_{ij}$ starts with $|\epsilon_i\mathbf m_i^\perp-\epsilon_j\mathbf m_j^\perp|^2/(2m_s^2)$. Terms linear in $D_{ij}$ therefore set the harmonic angular energy, and products $D_{ij}D_{kl}$ supply interactions that begin at fourth order. We write the spin Hamiltonian in this form,
\begin{equation}
\label{eq:nonlinear-general-bond-expansion}
	\mathcal H_{\rm eff}=F_0-m_s^2\sum_{i<j}\mathcal J_{ij}\epsilon_i\epsilon_jD_{ij} +\tfrac12\sum_{\substack{i<j\\ k<l}}\mathcal K_{ijkl}D_{ij}D_{kl}.
\end{equation}
The term linear in $D_{ij}$ is the bilinear exchange measured relative to the N\'eel reference, and $\mathcal K_{ijkl}=\mathcal K_{klij}$ couples two bonds. Since all $D_{ij}$ vanish in the reference state, $\mathcal H_{\rm eff}$ there equals $F_0$. The pair coefficients are determined by matching the harmonic expansion of the bilinear exchange to the microscopic transverse curvature in Eq.~\eqref{eq:neel-spin-curvatures}, $\mathcal J(\mathbf q)-\mathcal J(\bm Q)=K_\perp(\mathbf q)$. Here $\mathcal J(\mathbf q)$ is the Fourier transform of the pair coefficients. Inverting this relation across the Brillouin zone fixes every offsite $\mathcal J_{ij}$ before the quartic fit. The constant $\mathcal J(\bm Q)$ affects only the onsite coefficient, which contributes a constant at fixed length. This matching also fixes the quartic contribution generated by bilinear exchange on the fixed-length manifold. The products of distortions account for the remaining quartic response. A squared distortion changes the nonlinear cost on a single bond, and a product on distinct bonds makes the torque on one depend on the distortion of the other.

\begin{figure}[t]
\centering
\includegraphics[width=0.95\columnwidth]{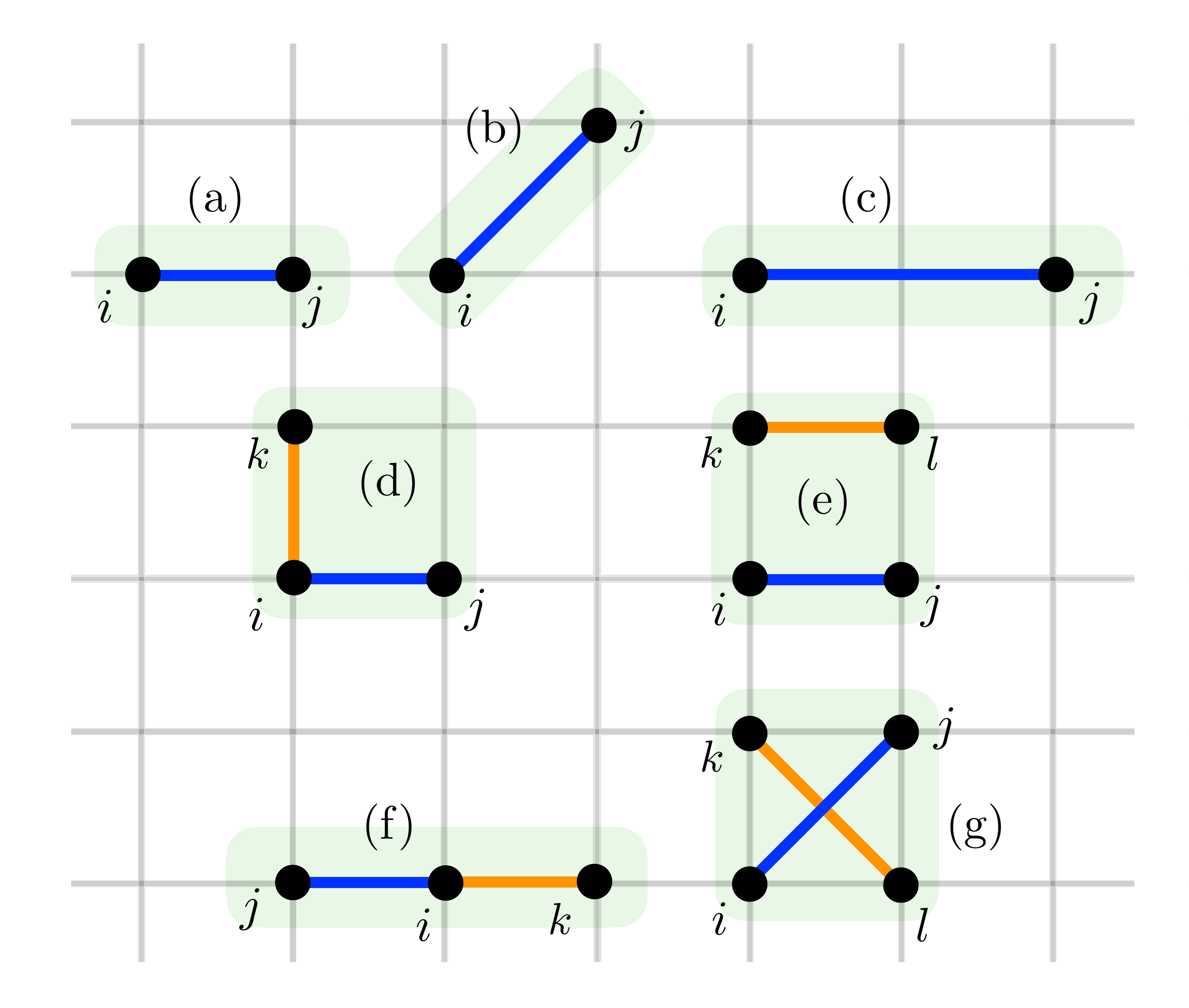}
\caption{Bond geometries of the seven quartic-leading interactions. Panels (a)--(c) represent $D_{ij}^2$ for a nearest-neighbor, diagonal, and distance-two axial bond, respectively. Panels (d) and (f) represent $D_{ij}D_{ik}$ on perpendicular and opposite collinear bonds, respectively. Panels (e) and (g) represent $D_{ij}D_{kl}$ on opposite plaquette edges and crossing diagonals, respectively. Each operator includes the symmetry-related placements on the lattice.}
\label{fig:nonlinear-four-spin}
\end{figure}

\begin{figure*}[t]
\centering
\includegraphics[width=0.9\textwidth]{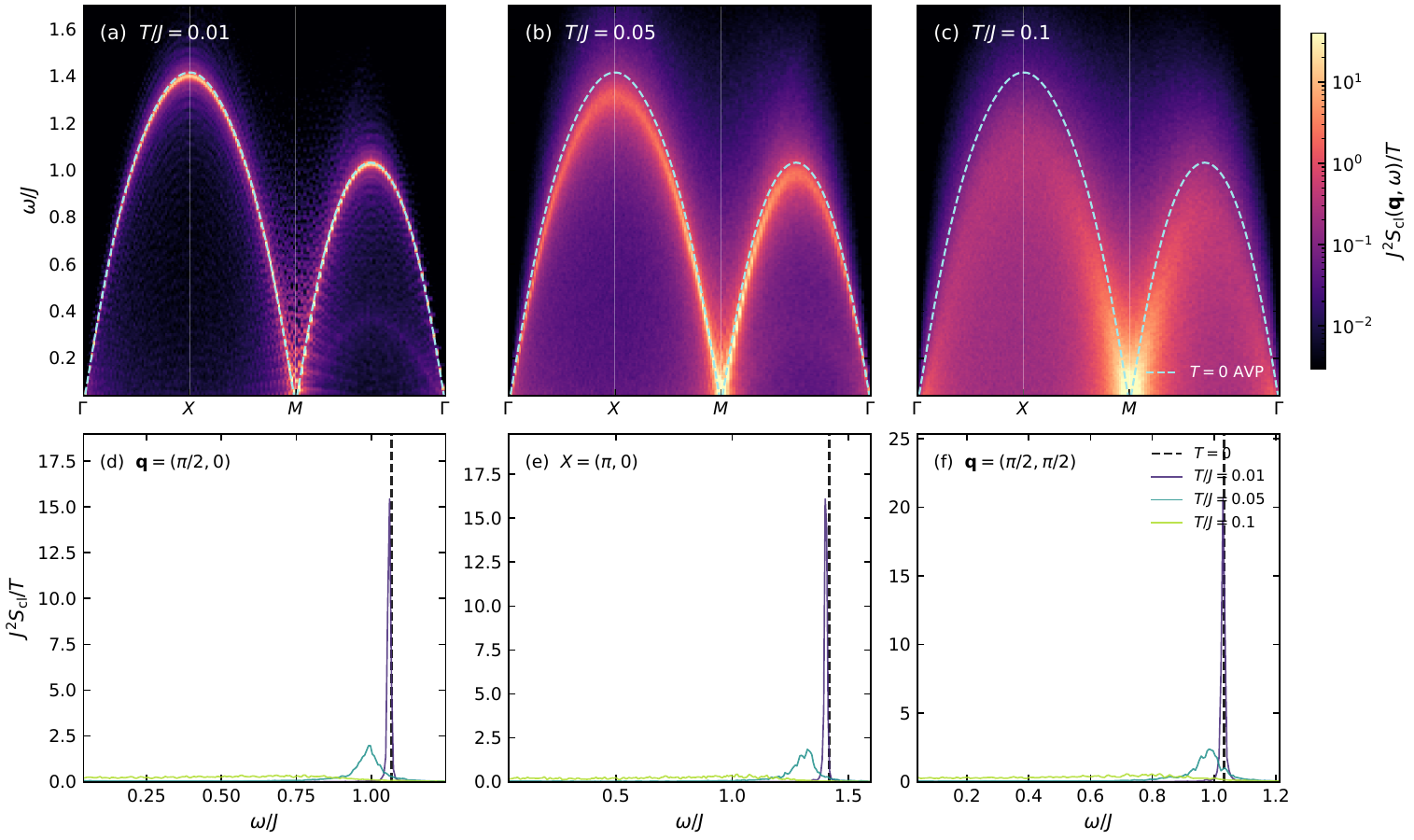}
\caption{Thermal spin spectra of the nonlinear AVP Hamiltonian on a $100\times100$ periodic square lattice at $U/t_{\rm nn}=4$. Panels (a)--(c) show $J^2S_{\rm cl}(\mathbf q,\omega;T)/T$ along $\Gamma$--$X$--$M$--$\Gamma$ at $T/J=0.01$, $0.05$, and $0.1$, respectively. Panels (d)--(f) compare frequency cuts at $\mathbf q=(\pi/2,0)$, $X=(\pi,0)$, and $\mathbf q=(\pi/2,\pi/2)$. Cyan dashed curves and black dashed lines mark the zero-temperature harmonic AVP frequencies.}
\label{fig:nonlinear-thermal-spectra}
\end{figure*}

We retain the seven short-range bond geometries shown in Fig.~\ref{fig:nonlinear-four-spin}. The first three are squared distortions on nearest-neighbor, diagonal, and distance-two axial bonds. The other four couple perpendicular bonds sharing a site, opposite edges of a plaquette, opposite collinear bonds sharing a site, and crossing plaquette diagonals. Each representative product is summed over translations and square-lattice symmetry equivalents to form an operator $\mathcal O_\alpha[D]$. The spatial approximation to the nonlinear part of Eq.~\eqref{eq:nonlinear-general-bond-expansion} is then
\begin{equation}
\label{eq:nonlinear-spin-hamiltonian}
\mathcal H_{\rm eff}=F_0+E_{\rm pair}[D]+\sum_{\alpha=1}^{7}c_\alpha\mathcal O_\alpha[D].
\end{equation}
Here $E_{\rm pair}[D]$ denotes the reference-subtracted bilinear exchange written explicitly as the second term of Eq.~\eqref{eq:nonlinear-general-bond-expansion}. Each $c_\alpha$ describes one symmetry class of bond pairs. The retained clusters are comparable in spatial extent, but they respond differently to a given spin texture. For example, distortions on opposite plaquette edges are weighted by $c_5$, whereas distortions along its crossing diagonals are weighted by $c_7$. These are distinct interactions despite acting on the same four sites. Consider a plaquette where the two moments on one sublattice undergo the same rotation and the other two keep their reference directions. On each diagonal the two moments still point in the same direction, so the $c_7$ product vanishes on that plaquette. All four edges are distorted, giving a finite $c_5$ contribution.

We fit the seven coefficients to constrained HF energy and torque residuals after accounting for the reference energy $F_0$ and the contributions from $E_{\rm pair}[D]$. Textures with different spatial patterns help distinguish combinations of the bond products that a single spin wave probes together. The energies constrain their values on the sampled configurations, while the torques also constrain how those values change upon rotating individual moments. Section~\ref{app:spatial-invariants} gives the precise bond sums, and Table~\ref{tab:nonlinear-fit-coefficients} lists the coefficients and identifies the associated geometries.

The next symmetry-allowed angular order is sixth. Bond products outside the seven retained geometries can also contribute at fourth order, so the fit and validation in Sec.~\ref{app:spatial-invariants} assess the accuracy of the spatial truncation. In the thermal simulations we evaluate the bond products on full spin directions, which preserves rotational invariance and fixes a particular finite-angle extension of the quartic theory.

\subsection{Thermal sampling and spin spectra}
\label{subsec:thermal-sampling}

Combining equilibrium Monte Carlo sampling with spin precession is an established route to thermal spectra in square-lattice antiferromagnets~\cite{WysinBishop1990,Park2024}. Here the same microscopic effective energy sets the equilibrium weights and generates the real-time torques. We sample initial spin configurations by Monte Carlo from the classical canonical distribution
\begin{equation}
\label{eq:nonlinear-thermal-ensemble}
dP_T=Z_T^{-1}\exp[-\mathcal H_{\rm eff}[\mathbf m]/T]\prod_i d\Omega_i,
\end{equation}
where $d\Omega_i$ is the solid-angle measure on the sphere of fixed moment length and $k_{\rm B}=1$. The temperature controls the distribution of spin orientations. The coefficients of the Hamiltonian come from the zero-electronic-temperature HF calculation and are held fixed across the thermal ensemble. Each sampled configuration then initializes conservative precession under Eq.~\eqref{eq:sdw-precession}, with the force calculated from $\mathcal H_{\rm eff}$. The dynamics preserves the spin lengths and energy and uses no damping or stochastic fields. At the harmonic level, each wavevector evolves at its own frequency, and changing the temperature only rescales the classical fluctuation amplitudes. The bond products in Eq.~\eqref{eq:nonlinear-spin-hamiltonian} instead make a local rotation respond to the instantaneous distortions on other bonds. In Fourier space these terms couple spin waves of different momenta. This interaction, together with the nonlinear terms already present in fixed-length pair precession, gives the thermal fluctuations a way to reshape the spectrum.

We compute the classical inelastic structure factor from the connected correlations of the evolving magnetization,
\begin{equation}
\label{eq:nonlinear-thermal-structure-factor}
S_{\rm cl}(\mathbf q,\omega;T)=\frac{1}{2\pi}\int dt\,e^{i\omega t}
\big\langle\delta\mathbf m_{\mathbf q}(t)\cdot\delta\mathbf m_{-\mathbf q}(0)\big\rangle_T,
\end{equation}
where $\mathbf m_{\mathbf q}=N^{-1/2}\sum_i e^{-i\mathbf q\cdot\mathbf r_i}\mathbf m_i$ and $\delta\mathbf m_{\mathbf q}$ denotes the fluctuation about the equilibrium mean. In practice, we remove the time-independent component from each trajectory and average its windowed Fourier power over the sampled initial configurations. The sampling, integration, and spectral estimator are described in Sec.~\ref{app:thermal-numerics}.

Figure~\ref{fig:nonlinear-thermal-spectra} compares three temperatures on a $100\times100$ periodic lattice, with $J=4t_{\rm nn}^2/U$. The plotted intensity is divided by $T$ to remove the leading temperature dependence of classical harmonic spectral weight. At $T/J=0.01$, the ridge follows the zero-temperature AVP dispersion from Eq.~\eqref{eq:neel-avp-dispersion}, and the frequency cuts show narrow peaks close to the harmonic frequencies. At $T/J=0.05$, the peaks shift down and broaden at all three selected momenta, with momentum-dependent line shapes. By $T/J=0.1$, the sharp peaks are strongly suppressed, the weight spans a wider frequency interval, and the momentum-resolved spectrum shows enhanced low-frequency intensity near $M=\bm Q$. This weight reflects antiferromagnetic correlations on the simulated lattice. In the isotropic two-dimensional short-range limit, the Mermin--Wagner theorem restricts long-range N\'eel order to zero temperature~\cite{MerminWagner1966}.

The softening and loss of sharp peaks arise within the conservative spin model. The observed widths reflect the interacting spin dynamics and the ensemble of initial configurations, with resolution set by the finite time record and Fourier window. The temperature-dependent peak positions and widths characterize the full effective dynamics, which includes the four-spin correction, the angular nonlinearity of the pair term, and the fixed-length spin kinematics. At the highest temperature shown, the ensemble also probes the finite-angle extension of the Hamiltonian beyond the small deformations used in the fit. The observed spectral redistribution at that temperature is thus a prediction of the fitted spin Hamiltonian.

\section{Discussion and conclusions}
\label{sec:discussion}

We have developed a perturbative construction of explicit energy functionals for spatially varying deformations of density-wave states. The expansion is organized by the amplitude of the deformation about an ordered equilibrium, and the quadratic kernel follows from the linear response of the constraining fields. This formulation is independent of the electronic solver. Within HF theory, linearizing the self-consistent orbital equations gives the density kernel of the checkerboard CDW and the spin kernels of the square- and triangular-lattice SDWs. For the SDWs, the resulting restoring torques generate spin waves. In the strong-coupling limit, the square-lattice dispersion reduces to the linear Holstein--Primakoff result for the Heisenberg antiferromagnet.

For the square-lattice N\'eel state, we extended the energy to describe finite rotations of the local moments. The microscopic quadratic kernel fixes the pair term, and fits to constrained HF energies and torques determine the coefficients of seven symmetry-allowed short-range terms that enter at quartic order. The resulting Hamiltonian sets both the Boltzmann weights for Monte Carlo sampling and the torques for conservative spin dynamics. As the sampling temperature increases, the spin-wave peaks soften and broaden. These changes arise from the thermal dynamics of the effective spin Hamiltonian, including the angular nonlinearities of the pair term and the fitted four-spin terms.

The use of constrained electronic states to describe collective spin dynamics has precedents in first-principles magnetism. Early adiabatic theories took the local magnetization directions as collective variables and derived equations of motion from the constrained electronic states~\cite{Antropov1995,Antropov1996,NiuKleinman1998,Niu1999}. Adiabatic spin-density-functional calculations have yielded spin-wave dispersions in itinerant magnets, including calculations based on the energies and Berry curvatures of frozen spin spirals~\cite{Halilov1998,GebauerBaroni2000,Bylander2000}. Related constrained tight-binding calculations have extracted effective exchange from the energy curvature of noncollinear configurations~\cite{Streib2022}. Here we apply the constrained-energy construction to spatial order-parameter fields that can include charge as well as spin. The amplitude expansion makes the energy explicit near an ordered state and allows nonlinear couplings between its fluctuations to be included order by order.

The close agreement with RPA clarifies when the adiabatic dynamics can be used at intermediate coupling. Because AVP and RPA start from the same ordered HF state, their comparison tests whether the static constrained energy and spin precession capture the collective frequencies obtained from the frequency-dependent electronic response. They do so most closely for the low-energy branches separated from the particle--hole continuum, including dispersions that depart appreciably from the leading Heisenberg result. The agreement is weaker where collective and electronic excitations occur in the same frequency range. This comparison supports using constrained energies from more accurate electronic solvers to calculate spin-wave dispersions in regimes with a comparable separation of scales.

The route beyond HF is to use a correlated electronic solver for the constrained states while organizing the expansion in powers of the deformation about the ordered equilibrium. Symmetry restricts the allowed terms at each order, and constrained energies or forces can determine their coefficients within a chosen spatial range. The resulting explicit functional would retain the effects of electronic correlations on the energy landscape and could be used to calculate harmonic dispersions and temperature-dependent spectra. For the latter, deriving the statistical measure of the retained collective variables from the electronic system remains an open problem. The classical Boltzmann ensemble used here provides a concrete starting point for examining how improvements to the constrained energy affect the thermal spectra.

The same expansion can be carried out about a spatially inhomogeneous equilibrium. Stripes in doped Hubbard and related models provide examples of reference states obtained from real-space Hartree--Fock and correlated solvers~\cite{Xu2011,WhiteScalapino1998,Zheng2017}. For a defect, the reference can be found by minimizing the energy in a sector selected by boundary conditions or phase winding. Vortex profiles in superconductors and strongly interacting Fermi superfluids, as well as $\mathbb{Z}_2$ vortices in triangular antiferromagnets, provide examples~\cite{Gygi1991,Madeira2016,KawamuraMiyashita1984}. Small deformations about the equilibrium texture then define a real-space curvature. Combining it with the collective equations of motion would give a numerical route to modes localized near a wall or vortex core and their coupling to extended modes. Calculations of stripe spectra and of collective modes associated with walls and vortices offer points of comparison~\cite{SeiboldLorenzana2005,Huang2018,HammerVorontsov2016,OkuboKawamura2010}. Where a defect also hosts low-energy electronic excitations, comparison with the frequency-dependent response about the same texture would test the range of validity of the adiabatic approximation.

\begin{acknowledgments}
This work was supported by the US Department of Energy Basic Energy Sciences under Contract No. DE-SC0020330. The authors acknowledge Research Computing at The University of Virginia for providing computational resources and technical support that have contributed to the results reported within this publication. 
\end{acknowledgments}

\appendix

\section{Source derivatives and the restricted inverse}
\label{app:constrained-response}

\subsection{Constrained curvature from the band Legendre transform}

At fixed particle number and temperature, the positive source in $\hat{\mathcal H}^*[\bm f]$ gives $\partial\mathcal G/\partial\bm f=\bm\phi$. On the branch of sources realizing the prescribed order, the differential of $F=\mathcal G-\bm f^{\mathsf T}\bm\phi$ is $dF=-\bm f^{\mathsf T}d\bm\phi$. Thus the derivative of the self-consistent source gives $\bm K=-\bm\chi^{-1}$ wherever the source and expectation value can be locally inverted. Here $\bm\chi$ includes the readjustment of the interacting state. Within MF-AVP one can instead first invert a response computed in a frozen one-particle potential, then account for the interaction feedback explicitly.

For the Hartree CDW and Hubbard HF calculations, the interaction energy is a function $E_{\rm int}(\bm\phi)$ of the retained expectations, including any charge channels before relaxation. Let $\bm v_{\rm HF}(\bm\phi)=\partial E_{\rm int}/\partial\bm\phi$ and $\bm v_{\rm HF}^{(0)}=\bm v_{\rm HF}(\bm\phi^{(0)})$. The total change of the potential in the reference Hamiltonian $H_0$ is
\begin{equation}
\label{eq:app-exact-source}
\bm v=\bm f+\bm v_{\rm HF}(\bm\phi)-\bm v_{\rm HF}^{(0)}.
\end{equation}
For these quadratic interaction functionals the difference of the HF potentials is exactly $\bm W(\bm\phi-\bm\phi^{(0)})$. The response to $\bm v$ is still nonlinear because the occupied orbitals change. At zero electronic temperature let $\mathcal E_{\rm band}(\bm v)$ be the sum of occupied eigenvalues of $H_0+\sum_{i,\alpha}v_i^\alpha A_i^\alpha$. Along a gapped branch, differentiation at fixed filling gives $\partial\mathcal E_{\rm band}/\partial\bm v=\bm\phi$ by the Hellmann--Feynman relation. For the source that produces $\bm\phi$, the constrained energy is
\begin{equation}
\label{eq:app-band-legendre}
\begin{aligned}
F[\bm\phi]={}&\mathcal E_{\rm band}(\bm v)
-(\bm v_{\rm HF}^{(0)}+\bm v)^{\mathsf T}\bm\phi\\
&+E_{\rm int}(\bm\phi).
\end{aligned}
\end{equation}
The subtraction removes the full one-particle potential, including its reference value, so that the interaction is counted through $E_{\rm int}$. In this energy formula the reference band sum includes the common Hartree shift even when that shift is omitted from a band dispersion. Differentiating cancels the terms proportional to $d\bm v$. The remaining coefficient of $d\bm\phi$ is $\bm v_{\rm HF}(\bm\phi)-\bm v_{\rm HF}^{(0)}-\bm v=-\bm f$. The second derivative of the band Legendre term is $-\bm\chi_0^{-1}$ on invertible channels, while that of $E_{\rm int}$ is $\bm W$. This gives Eq.~\eqref{eq:mf-avp-aux-kernel} and is also the starting point for the higher-order source inversion in Sec.~\ref{app:nonlinear-response}.

\subsection{Null sources, accessible deformations, and zero curvature}

To characterize the space of linearly accessible deformations, contract the static band response with a real source $\bm v$. With $V_{\bm v}=\sum_{i,\alpha}v_i^\alpha A_i^\alpha$, Eq.~\eqref{eq:mf-avp-bare-susceptibility} gives
\begin{equation}
\label{eq:app-response-null}
\bm v^{\mathsf T}\bm\chi_0\bm v
=-2\sum_{\substack{a\in\mathrm{occ}\\b\in\mathrm{emp}}}
\frac{|\langle b|V_{\bm v}|a\rangle|^2}{\epsilon_b-\epsilon_a}.
\end{equation}
The matrix is negative semidefinite for the positive-source convention, and its kernel consists of fields with vanishing occupied--empty blocks. For example, a uniform charge source shifts all one-particle energies equally at fixed filling, leaving the occupied projector unchanged. If a Hermitian operator commutes with the reference Hamiltonian, its source also has no occupied--empty block at a gapped reference. The uniform longitudinal spin component in the collinear N\'eel state is such an example.

Let $\mathcal A=(\ker\bm\chi_0)^\perp=\operatorname{ran}\bm\chi_0$, and let $P$ be the orthogonal projector onto $\mathcal A$. Write the spectral decomposition on its nonzero eigenvalues $\lambda_a<0$ as $\bm\chi_0=\sum_a\lambda_a\mathbf u_a\mathbf u_a^{\mathsf T}$. An inverse that acts on the full space and vanishes on the null channels is
\begin{equation}
\label{eq:app-bare-pseudoinverse}
\bm\chi_0^+=\sum_{\lambda_a\ne0}
\frac{\mathbf u_a\mathbf u_a^{\mathsf T}}{\lambda_a},
\qquad
\bm\chi_0\bm\chi_0^+=\bm\chi_0^+\bm\chi_0=P.
\end{equation}
To first order a prescribed deformation must satisfy $P\delta\bm\phi=\delta\bm\phi$. Its total source is $\bm\chi_0^+\delta\bm\phi$ up to a null source, so the feedback relation gives
\begin{equation}
\label{eq:app-projected-kernel}
P\bm f=-\bm K_{\mathcal A}\delta\bm\phi,\qquad
\bm K_{\mathcal A}=P\bm W P-\bm\chi_0^+ .
\end{equation}
Here $\bm K_{\mathcal A}$ is understood as an operator on $\mathcal A$. For a truly redundant field, such as the uniform density shift at fixed filling, one can fix its coefficient by a gauge choice. A channel can also be null only at the reference state. Its response then starts at higher order, and the linear inversion determines only the tangent directions $\delta\bm\phi\in\mathcal A$.

A Goldstone direction is distinct from a null source. Let $\mathbf g$ be the infinitesimal change of $\bm\phi^{(0)}$ along a continuous symmetry orbit. The rotated mean-field states also have $\bm f=\bm 0$, so differentiating their self-consistency equation gives
\begin{equation}
\label{eq:app-symmetry-null}
\mathbf g=\bm\chi_0\bm W\mathbf g,\qquad
\bm K_{\mathcal A}\mathbf g=0 .
\end{equation}
The first equality ensures that $\mathbf g$ belongs to $\mathcal A$. The second expresses cancellation of the feedback and inverse band response. The bare inverse can therefore be well defined along $\mathbf g$ even though the self-consistent source-to-order-parameter map is singular there. With $P$ implicit, if $\bm K_{\mathcal A}$ is nonsingular, the full response is $\bm\chi=-\bm K_{\mathcal A}^{-1}$. At a symmetry zero mode the curvature can be computed directly from Eq.~\eqref{eq:app-projected-kernel}. One can fix the orientation of the ordered reference when a finite static susceptibility is needed in the remaining directions.

\section{Constrained perturbation theory and the CDW}
\label{app:cdw-perturbation}

\subsection{Self-consistent checkerboard state}
\label{app:cdw-orbital-response}

Write $\eta_i=(-1)^{x_i+y_i}$ for the two sublattices and $n_i^{(0)}=1/2+\eta_i\delta n$ for the checkerboard ansatz. Hartree decoupling on each bond gives
\begin{equation}
\label{eq:app-cdw-decoupling}
\hat n_i\hat n_j\simeq n_i^{(0)}\hat n_j+n_j^{(0)}\hat n_i-n_i^{(0)}n_j^{(0)}.
\end{equation}
Since $\eta_j=-\eta_i$ on a nearest-neighbor bond, the potential at $i$ is $2V-\eta_i\Delta_c$, with $\Delta_c=4V\delta n$. The common shift $2V$ is absorbed into the chemical potential at half filling. Hopping connects opposite sublattices and in a sublattice basis gives the $2\times2$ matrix
\begin{equation}
\label{eq:app-cdw-sublattice-hamiltonian}
H_0^{AB}(\mathbf k)=
\begin{pmatrix}
-\Delta_c & \xi_{\mathbf k}\\
\xi_{\mathbf k} & \Delta_c
\end{pmatrix},
\qquad \mathbf k\in\mathrm{RBZ}.
\end{equation}
The sublattice basis consists of the sum and difference of the plane waves at $\mathbf k$ and $\mathbf k+\bm Q$, divided by $\sqrt2$. Changing back to the folded plane waves gives Eq.~\eqref{eq:cdw-reference-hamiltonian}. Diagonalizing Eq.~\eqref{eq:app-cdw-sublattice-hamiltonian} gives the band energies relative to the common shift,
\begin{equation}
\label{eq:app-cdw-band-energies}
\varepsilon_{\pm}(\mathbf k)=\pm E_{\mathbf k},\qquad
E_{\mathbf k}=\sqrt{\xi_{\mathbf k}^2+\Delta_c^2}.
\end{equation}
The gap is $2\Delta_c$ for $\Delta_c>0$, attained at $\xi_{\mathbf k}=0$.

At zero electronic temperature the lower spinless band is filled. Its eigenstate has weight $(1+\Delta_c/E_{\mathbf k})/2$ on sublattice $A$ and $(1-\Delta_c/E_{\mathbf k})/2$ on $B$. The occupation per site on either sublattice is the corresponding weight summed over the reduced Brillouin zone and divided by $N/2$. Thus
\begin{equation}
\label{eq:app-cdw-occupations}
n_A+n_B=1,\qquad
n_A-n_B=\frac{2\Delta_c}{N}\sum_{\mathbf k\in\mathrm{RBZ}}\frac{1}{E_{\mathbf k}}.
\end{equation}
Equating the difference to $2\delta n$ and using $\Delta_c=4V\delta n$ gives the gap equation for the ordered branch,
\begin{equation}
\label{eq:app-cdw-gap}
1=\frac{4V}{N}\sum_{\mathbf k\in\mathrm{RBZ}}\frac{1}{E_{\mathbf k}}
=\frac{2V}{N}\sum_{\mathbf k\in\mathrm{BZ}}\frac{1}{E_{\mathbf k}}.
\end{equation}
The unfolded sum is twice the reduced-zone sum since $E_{\mathbf k+\bm Q}=E_{\mathbf k}$. The occupied band sum per site before subtracting the Hartree double counting is $V-N^{-1}\sum_{\mathbf k\in\mathrm{RBZ}}E_{\mathbf k}$. The bond term to subtract is $2V n_A n_B=V/2-2V(\delta n)^2$. This gives the mean-field energy per site
\begin{equation}
\label{eq:app-cdw-mf-energy}
e_{\rm CDW}(\Delta_c)
=\frac V2+\frac{\Delta_c^2}{8V}
-\frac1N\sum_{\mathbf k\in\mathrm{RBZ}}E_{\mathbf k}.
\end{equation}
Its stationary condition at $\Delta_c\ne0$ gives Eq.~\eqref{eq:app-cdw-gap}. In the thermodynamic limit the sum in the gap equation diverges as $\Delta_c\to0$ because of the nested half-filled band. At large $V/t_{\rm nn}$, $E_{\mathbf k}\simeq\Delta_c$ gives $\Delta_c\simeq 2V$ and hence $\delta n\to1/2$, the checkerboard with alternating filled and empty sites.

\subsection{Density response and amplitude curvature}

To evaluate the density response, it is convenient to use the band projectors in the folded momentum basis,
\begin{equation}
\label{eq:app-cdw-band-projectors}
P_\pm(\mathbf k)=\frac{1}{2}\left[
\mathbf 1\pm\frac{\xi_{\mathbf k}\tau_z-\Delta_c\tau_x}{E_{\mathbf k}}
\right].
\end{equation}

A density vertex carrying $\mathbf p$ takes $\mathbf k$ to $\mathbf k+\mathbf p$ and $\mathbf k+\bm Q$ to $\mathbf k+\mathbf p+\bm Q$. It is the identity between the corresponding two-component bases. When the outgoing momentum lies outside the chosen reduced zone, we keep its extended-zone label, which is equivalent to exchanging the folded components if it is shifted by $\bm Q$. The squared interband matrix element is
\begin{equation}
\label{eq:app-cdw-interband-weight}
\begin{aligned}
\mathrm{Tr}[P_+(\mathbf k+\mathbf p)P_-(\mathbf k)]
=\frac12\left(1-
\frac{\xi_{\mathbf k}\xi_{\mathbf k+\mathbf p}+\Delta_c^2}
{E_{\mathbf k}E_{\mathbf k+\mathbf p}}\right).
\end{aligned}
\end{equation}
At zero temperature the occupied-to-empty transition contributes with denominator $-(E_{\mathbf k}+E_{\mathbf k+\mathbf p})$. The reverse contribution has the same sum after relabeling the momenta. Thus the static response is $-2/N$ times the reduced-zone sum of the trace divided by $E_{\mathbf k}+E_{\mathbf k+\mathbf p}$. The integrand is invariant under $\mathbf k\mapsto\mathbf k+\bm Q$, so replacing the reduced-zone sum by half the full-zone sum gives the prefactor $-1/(2N)$ multiplying $\mathcal C_{\mathbf k,\mathbf p}$ in Eq.~\eqref{eq:cdw-aux-response}.

At $\mathbf p=\mathbf 0$ the matrix element vanishes by orthogonality, as expected from the uniform-density null source in Sec.~\ref{app:constrained-response}. The way this channel is approached can be obtained directly from the coherence factor. Write $\hat{\mathbf d}_{\mathbf k}=(-\Delta_c,0,\xi_{\mathbf k})/E_{\mathbf k}$ so that $\mathcal C_{\mathbf k,\mathbf p}=1-\hat{\mathbf d}_{\mathbf k}\cdot\hat{\mathbf d}_{\mathbf k+\mathbf p}$. For a fixed nonzero gap the quadratic term in this difference is $\tfrac12|(\mathbf p\cdot\nabla_{\mathbf k})\hat{\mathbf d}_{\mathbf k}|^2$. The static susceptibility is even in $\mathbf p$, so the small-momentum expansion of Eq.~\eqref{eq:cdw-aux-response} gives
\begin{equation}
\label{eq:app-cdw-long-wavelength}
\chi_0(\mathbf p)
=-\frac{\Delta_c^2}{8N}\sum_{\mathbf k\in\mathrm{BZ}}
\frac{(\mathbf p\cdot\nabla_{\mathbf k}\xi_{\mathbf k})^2}{E_{\mathbf k}^5}
+O(|\mathbf p|^4).
\end{equation}
The bare response tends quadratically to zero, and the $-1/\chi_0(\mathbf p)$ term makes very long wavelength modulations of the total density costly. The slowly varying modulations of the checkerboard amplitude instead occur at momenta near $\bm Q$ in the original zone.

With the Fourier convention in the main text, the inverse on the nonuniform density modes is
\begin{equation}
\label{eq:app-cdw-restricted-inverse}
(\chi_0^+)_{ij}=
\frac{1}{N}\sum_{\mathbf p\ne\mathbf 0}
\frac{e^{i\mathbf p\cdot(\mathbf r_i-\mathbf r_j)}}{\chi_0(\mathbf p)}.
\end{equation}
Its product with $\chi_0$ is $P_{ij}=\delta_{ij}-1/N$. The nearest-neighbor interaction has row sum $4V$, so $P\bm W P$ has site entries $V(\mathsf A_{ij}-4/N)$, where $\mathsf A_{ij}=1$ for nearest neighbors and zero otherwise. The real-space kernel in the fixed-filling sector is consequently
\begin{equation}
\label{eq:app-cdw-real-space-kernel}
(K_n)_{ij}=V(\mathsf A_{ij}-4/N)-(\chi_0^+)_{ij}.
\end{equation}
Fourier transforming this expression for $\mathbf p\ne\mathbf 0$ recovers Eq.~\eqref{eq:cdw-density-kernel}.

At the ordering vector $\bm Q$, $\xi_{\mathbf k+\bm Q}=-\xi_{\mathbf k}$ gives a particularly simple amplitude response. Define $D_c=(2N)^{-1}\sum_{\mathbf k\in\mathrm{BZ}}\Delta_c^2/E_{\mathbf k}^3$. Using the gap equation~\eqref{eq:app-cdw-gap} gives
\begin{equation}
\label{eq:app-cdw-amplitude-curvature}
\begin{aligned}
-\chi_0(\bm Q)&=\frac{1}{2N}\sum_{\mathbf k\in\mathrm{BZ}}
\frac{\xi_{\mathbf k}^2}{E_{\mathbf k}^3}
=\frac{1}{4V}-D_c,\\
K_n(\bm Q)&=\frac{(4V)^2D_c}{1-4V D_c}.
\end{aligned}
\end{equation}
Both $D_c$ and $\tfrac{1}{4V}-D_c$ are positive on the ordered branch for nonzero hopping. A change $\delta a\,(-1)^{x_i+y_i}$ of the local density produces the Fourier amplitude $\delta n_{\bm Q}=\sqrt N\,\delta a$, so the quadratic energy cost per site is $K_n(\bm Q)(\delta a)^2/2$.

\section{SDW perturbation theory and harmonic dynamics}
\label{app:sdw-perturbation}

\subsection{Self-consistent N\'eel state and the strong-coupling response}
\label{app:neel-response}

The collinear ansatz at half filling has $n_i^{(0)}=1$ and $\mathbf m_i^{(0)}=\eta_i m_s\hat{\mathbf z}$, with $\eta_i=(-1)^{x_i+y_i}$. For spin projection $\lambda=\pm1$, Eq.~\eqref{eq:sdw-hf-energy} gives the local potential $U/2-\lambda\eta_i\Delta_s$, with $\Delta_s=Um_s$. After absorbing $U/2$ into the chemical potential, each spin sector has the sublattice matrix
\begin{equation}
\label{eq:app-neel-sublattice-hamiltonian}
H_{0,\lambda}^{AB}(\mathbf k)=
\begin{pmatrix}
-\lambda\Delta_s & \xi_{\mathbf k}\\
\xi_{\mathbf k} & \lambda\Delta_s
\end{pmatrix}.
\end{equation}
Changing to the folded plane-wave basis gives the spin block of Eq.~\eqref{eq:sdw-reference-hamiltonian}. The two spin projections have degenerate band energies
\begin{equation}
\label{eq:app-neel-band-energies}
\varepsilon_{\lambda,\pm}(\mathbf k)=\pm E_{\mathbf k},\qquad
E_{\mathbf k}=\sqrt{\xi_{\mathbf k}^2+\Delta_s^2}.
\end{equation}
The gap at the folded-band crossing is $2\Delta_s$.

The lower band is filled for each spin projection. Its weights on sublattices $A$ and $B$ are $(1+\lambda\Delta_s/E_{\mathbf k})/2$ and $(1-\lambda\Delta_s/E_{\mathbf k})/2$, respectively. If $n_{A,\lambda}$ and $n_{B,\lambda}$ denote the densities per site of spin $\lambda$, the occupied weights give
\begin{equation}
\label{eq:app-neel-occupations}
n_{A,\lambda}=n_{B,-\lambda}=\frac12+\lambda m_s,\qquad
m_s=\frac{\Delta_s}{N}\sum_{\mathbf k\in\mathrm{RBZ}}\frac{1}{E_{\mathbf k}}.
\end{equation}
Thus the spin-summed charge is unity on both sublattices. Substitution of $\Delta_s=Um_s$ gives the self-consistency condition
\begin{equation}
\label{eq:app-neel-gap}
1=\frac{U}{N}\sum_{\mathbf k\in\mathrm{RBZ}}\frac{1}{E_{\mathbf k}}
=\frac{U}{2N}\sum_{\mathbf k\in\mathrm{BZ}}\frac{1}{E_{\mathbf k}}.
\end{equation}

The occupied band energies enter with a factor of two from spin. Subtracting the mean-field double counting in the interaction gives the energy per site
\begin{equation}
\label{eq:app-neel-mf-energy}
e_{\rm SDW}(\Delta_s)
=\frac{U}{4}+\frac{\Delta_s^2}{U}
-\frac{2}{N}\sum_{\mathbf k\in\mathrm{RBZ}}E_{\mathbf k}.
\end{equation}
Equation~\eqref{eq:app-neel-gap} is its nonzero stationary solution. As in the CDW, nesting makes the gap-equation sum divergent at zero gap in the thermodynamic limit. At large $U/t_{\rm nn}$ the gap equation gives $\Delta_s\simeq U/2$ and $m_s\to1/2$. In either square-lattice gap equation, the electronic thermal extension replaces $1/E_{\mathbf k}$ by $\tanh[E_{\mathbf k}/(2T)]/E_{\mathbf k}$, using the difference of the upper and lower band occupations at half filling. The reference states used for the response in this work are at zero electronic temperature.

In the folded basis the projectors for each spin are
\begin{equation}
\label{eq:app-neel-band-projectors}
P_{\lambda,\pm}(\mathbf k)=\frac12
\left[\mathbf 1\pm\frac{\xi_{\mathbf k}\tau_z-\lambda\Delta_s\tau_x}{E_{\mathbf k}}\right].
\end{equation}
For the diagonal spin response, the trace between the occupied and empty orbital projectors gives
\begin{equation}
\label{eq:app-neel-interband-weight}
\mathrm{Tr}[P_{\lambda',+}(\mathbf k+\mathbf q)P_{\lambda,-}(\mathbf k)]
=\frac12\left(1-
\frac{\xi_{\mathbf k}\xi_{\mathbf k+\mathbf q}
+\lambda\lambda'\Delta_s^2}{E_{\mathbf k}E_{\mathbf k+\mathbf q}}
\right).
\end{equation}
Here $\lambda'=\lambda$ for the longitudinal vertex and $\lambda'=-\lambda$ for a transverse vertex. Each squared spin matrix element contributes $1/4$, and the two initial spin projections give identical traces. Including both transition directions and unfolding the momentum sum therefore gives $-1/(4N)$ times the full-zone sum of the coherence factor divided by the transition energy, as in Eq.~\eqref{eq:neel-aux-response}.

At the two special momenta $\mathbf 0$ and $\bm Q$, Eq.~\eqref{eq:neel-aux-response} reduces to simple band sums. In particular, set $D_s=(4N)^{-1}\sum_{\mathbf k\in\mathrm{BZ}}\Delta_s^2/E_{\mathbf k}^3$. The gap equation~\eqref{eq:app-neel-gap} then gives
\begin{equation}
\label{eq:app-neel-special-response}
\begin{aligned}
-\chi_{0,\parallel}(\mathbf 0)&=0,&
-\chi_{0,\perp}(\bm Q)&=\frac{1}{2U},\\
-\chi_{0,\perp}(\mathbf 0)&=D_s,&
-\chi_{0,\parallel}(\bm Q)&=\frac{1}{2U}-D_s.
\end{aligned}
\end{equation}
For the staggered transverse source, the orbital projectors in the interband matrix element coincide after shifting by $\bm Q$ and flipping spin, so the orbital trace is unity. The resulting $\chi_{0,\perp}(\bm Q)$ gives $K_\perp(\bm Q)=0$, an instance of Eq.~\eqref{eq:app-symmetry-null}. For the staggered longitudinal source, the trace contains $\xi_{\mathbf k}^2/E_{\mathbf k}^2$ instead. The corresponding curvature is
\begin{equation}
\label{eq:app-neel-longitudinal-curvature}
K_\parallel(\bm Q)
=\frac{(2U)^2D_s}{1-2U D_s}.
\end{equation}
It is positive at nonzero gap and hopping, since $0<D_s<1/(2U)$. The distinct curvatures describe rotation of the ordered moment and a change in its magnitude within the same ordered state.

For the strong-coupling expansion, use $\langle\cdots\rangle_{\mathbf k}=N^{-1}\sum_{\mathbf k\in\mathrm{BZ}}(\cdots)$ and take $\Delta_s\gg t_{\rm nn}$. Expanding the coherence factor and the transition denominator together gives
\begin{equation}
\label{eq:app-neel-strong-coupling}
\begin{aligned}
-4\Delta_s\chi_{0,\perp}(\mathbf q)
={}&1-\frac{\langle \xi_{\mathbf k}^2+\xi_{\mathbf k+\mathbf q}^2+
\xi_{\mathbf k}\xi_{\mathbf k+\mathbf q}\rangle_{\mathbf k}}
{2\Delta_s^2}\\[-1pt]
&+O(t_{\rm nn}^4/\Delta_s^4).
\end{aligned}
\end{equation}
The required moments of the dispersion are
\begin{equation}
\label{eq:app-square-band-moments}
\langle\xi_{\mathbf k}^2\rangle_{\mathbf k}=4t_{\rm nn}^2,\qquad
\langle\xi_{\mathbf k}\xi_{\mathbf k+\mathbf q}\rangle_{\mathbf k}
=4t_{\rm nn}^2\gamma_{\mathbf q}.
\end{equation}
Expanding the gap equation gives $2\Delta_s/U=1-2t_{\rm nn}^2/\Delta_s^2+O(t_{\rm nn}^4/\Delta_s^4)$, so $m_s=1/2-4t_{\rm nn}^2/U^2+O(t_{\rm nn}^4/U^4)$. The leading term in $-1/\chi_{0,\perp}$ cancels the interaction curvature $-2U$, so the subleading correction to the gap enters the leading exchange contribution. Using Eq.~\eqref{eq:app-square-band-moments} in the inverse response gives
\begin{equation}
\label{eq:app-neel-exchange-kernel}
K_\perp(\mathbf q)=4J(1+\gamma_{\mathbf q})+O(t_{\rm nn}^4/U^3),
\qquad J=\frac{4t_{\rm nn}^2}{U}.
\end{equation}
The coupled transverse coordinates in Eq.~\eqref{eq:neel-avp-dispersion} involve $\mathbf q$ and $\mathbf q+\bm Q$. Since $\gamma_{\mathbf q+\bm Q}=-\gamma_{\mathbf q}$, their leading curvatures give the Heisenberg frequency in Eq.~\eqref{eq:square-heisenberg-dispersion}.

\subsection{Triangular-lattice reference matrices and spin reduction}
\label{app:triangular-response}

Let $p$ be the number of magnetic sublattices and $\bm Q$ the ordering vector of the chosen triangular reference. In the basis $|\mathbf k+r\bm Q,\sigma\rangle$, with $r=0,\ldots,p-1$ and $\mathbf k$ in the magnetic Brillouin zone, define $T_p|r\rangle=|r+1\bmod p\rangle$. A Fourier component $e^{i\bm Q\cdot\mathbf r_i}$ of a local potential acts as $T_p$. In lattice momentum components $k_\mu=\mathbf k\cdot\mathbf a_\mu$, the hopping energy and its folded matrix are
\begin{equation}
\label{eq:app-triangular-band}
\begin{aligned}
\xi_{\mathbf k}&=-2t_{\rm nn}[\cos k_1+\cos k_2+\cos(k_2-k_1)],\\
[\bm\Xi_p(\mathbf k)]_{rr'}&=\delta_{rr'}\xi_{\mathbf k+r\bm Q}.
\end{aligned}
\end{equation}

For zigzag order, the discrete Fourier coefficients of $(1,1,-1,-1)$ at harmonics $1$ and $-1$ are $(1-i)/2$ and $(1+i)/2$. With the moment along $\hat{\mathbf z}$ on the first sublattice, the $8\times8$ reference matrix is
\begin{equation}
\label{eq:app-zigzag-hamiltonian}
\begin{aligned}
H_{0,{\rm zz}}(\mathbf k)
={}&\bm\Xi_4(\mathbf k)\otimes\mathbf 1\\
&-\frac{Um_{\rm zz}}{2}
\big[(1-i)T_4+(1+i)T_4^\dagger\big]\otimes\sigma_z ,
\end{aligned}
\end{equation}
where $m_{\rm zz}$ is the moment magnitude and $\bm Q=\bm Q_{\rm zz}$. In the coplanar state, the spin matrix along the local direction at angle $\theta$ is $e^{i\theta}\sigma_-+e^{-i\theta}\sigma_+$, with $\sigma_\pm=(\sigma_x\pm i\sigma_y)/2$. Setting $\theta=\mathbf K\cdot\mathbf r_i$ gives the $6\times6$ reference matrix
\begin{equation}
\label{eq:app-120-hamiltonian}
\begin{aligned}
H_{0,120}(\mathbf k)={}&\bm\Xi_3(\mathbf k)\otimes\mathbf 1\\
&-Um_{120}\big(T_3\otimes\sigma_-+T_3^\dagger\otimes\sigma_+\big),
\end{aligned}
\end{equation}
where $\bm Q=\mathbf K$ and $m_{120}$ is the moment magnitude. Both matrices omit the uniform Hartree shift $U/2$. In the $120^\circ$ state, a translation accompanied by a spin rotation relates all sites. In the zigzag state, a translation exchanging the two spin signs and the lattice inversion that exchanges the first two sublattices likewise relate the sites for scalar observables. Thus the reference charges are equal on all sublattices at half filling.

The zigzag matrix splits into two four-dimensional spin blocks with the same eigenvalues. Multiplying each folded component by $(-1)^r$ leaves $\bm\Xi_4$ invariant and changes the signs of $T_4$ and $T_4^\dagger$, thereby mapping the two spin blocks into each other. To obtain $m_{\rm zz}$, fill the bands at zero temperature with $N$ electrons and set the moment to the spin projection along the local zigzag direction. Equivalently, if $\Delta_{\rm zz}=Um_{\rm zz}$ and $\varepsilon_{\nu,\mathbf k}$ are the eigenvalues of Eq.~\eqref{eq:app-zigzag-hamiltonian}, the stationarity and filling conditions are
\begin{equation}
\label{eq:app-zigzag-self-consistency}
\begin{aligned}
m_{\rm zz}
&=-\frac{1}{2N}\sum_{\mathbf k\in\mathrm{MBZ},\nu}
n_{\nu,\mathbf k}^{\rm occ}
\frac{\partial\varepsilon_{\nu,\mathbf k}}{\partial\Delta_{\rm zz}},\\
1&=\frac{1}{N}\sum_{\mathbf k\in\mathrm{MBZ},\nu}n_{\nu,\mathbf k}^{\rm occ}.
\end{aligned}
\end{equation}
The first line follows because the derivative of the reference Hamiltonian with respect to $\Delta_{\rm zz}$ is minus the local Pauli matrix projected along the zigzag pattern. The factor $1/2$ converts it to the local spin. At the insulating reference the four lowest bands are occupied at each reduced momentum. For either triangular texture, the mean-field energy per site in terms of the shifted eigenvalues is
\begin{equation}
\label{eq:app-triangular-mf-energy}
e_{\rm HF}(m)=\frac U4+Um^2+
\frac1N\sum_{\mathbf k\in\mathrm{MBZ},\nu}
n_{\nu,\mathbf k}^{\rm occ}\varepsilon_{\nu,\mathbf k}.
\end{equation}
Here $m$ is the common moment magnitude. The constant restores the uniform Hartree contribution after double counting is subtracted, and $Um^2$ corrects the double counting of exchange. Stationarity on an insulating branch with respect to $m$ gives the first line of Eq.~\eqref{eq:app-zigzag-self-consistency} for zigzag order.

For the $120^\circ$ spiral, Eq.~\eqref{eq:app-120-hamiltonian} couples $|\mathbf k,\uparrow\rangle$ only to $|\mathbf k+\mathbf K,\downarrow\rangle$, with matrix element $-\Delta_{120}=-Um_{120}$. Taking $\mathbf k$ over the original Brillouin zone counts each such pair once. The pair Hamiltonian and its two energies are separated conveniently by subtracting the average band energy,
\begin{equation}
\label{eq:app-120-pair-hamiltonian}
H_{\rm pair}(\mathbf k)
=\begin{pmatrix}
\xi_{\mathbf k} & -\Delta_{120}\\
-\Delta_{120} & \xi_{\mathbf k+\mathbf K}
\end{pmatrix}.
\end{equation}
Diagonalizing this block gives
\begin{equation}
\label{eq:app-120-dispersion}
\begin{aligned}
\varepsilon_{\mathbf k,\pm}
&=\bar\xi_{\mathbf k}\pm R_{\mathbf k},\qquad
R_{\mathbf k}=\sqrt{d_{\mathbf k}^2+\Delta_{120}^2},\\
\bar\xi_{\mathbf k}
&=\frac{\xi_{\mathbf k}+\xi_{\mathbf k+\mathbf K}}{2},
\qquad d_{\mathbf k}=\frac{\xi_{\mathbf k}-\xi_{\mathbf k+\mathbf K}}{2}.
\end{aligned}
\end{equation}
Each occupied lower state contributes $\Delta_{120}/(2R_{\mathbf k})$ to the spin along the spiral and each upper state contributes the opposite. With $n_{\mathbf k,\pm}^{\rm occ}=\Theta(\mu-\varepsilon_{\mathbf k,\pm})$, where $\mu$ is measured relative to the Hartree shift, the gap and filling equations are
\begin{equation}
\label{eq:app-120-gap}
\begin{aligned}
1&=\frac{U}{2N}\sum_{\mathbf k\in\mathrm{BZ}}
\frac{n_{\mathbf k,-}^{\rm occ}-n_{\mathbf k,+}^{\rm occ}}{R_{\mathbf k}},\\
1&=\frac1N\sum_{\mathbf k\in\mathrm{BZ}}
\left(n_{\mathbf k,-}^{\rm occ}+n_{\mathbf k,+}^{\rm occ}\right).
\end{aligned}
\end{equation}
For the insulating solution, the lower branch is entirely occupied and the upper branch is empty. The insulating criterion is the indirect separation $\min_{\mathbf k}\varepsilon_{\mathbf k,+}>\max_{\mathbf k}\varepsilon_{\mathbf k,-}$. The momentum-dependent band center $\bar\xi_{\mathbf k}$ enters this criterion, whereas the direct separation at each $\mathbf k$ is $2R_{\mathbf k}$.

The charge and spin vertices are $\mathsf S^n=\mathbf 1$ and $\mathsf S^\alpha=\sigma^\alpha/2$ for $\alpha=x,y,z$. Write $u_{\mu,\mathbf k}$ for a band eigenvector in the folded basis and $\varepsilon_{\mu,\mathbf k}$ for its eigenvalue. A positive source at physical momentum $\mathbf q+h\bm Q$, where $\mathbf q$ is reduced, has vertex
\begin{equation}
\label{eq:app-folded-vertex}
M_h^\alpha=
u_{\nu,\mathbf k+\mathbf q}^\dagger
(T_p^h\otimes\mathsf S^\alpha)u_{\mu,\mathbf k},
\end{equation}
where $M_h^\alpha$ depends on $\nu,\mu,\mathbf k,\mathbf q$ and the $N^{-1/2}$ Fourier normalization is included in the response below. If $\mathbf k+\mathbf q$ is outside the magnetic zone, its spinor is expressed in the extended folded basis, with the corresponding cyclic relabeling of its components. For Fourier components normalized by $N^{-1/2}$, the bare response is
\begin{equation}
\label{eq:app-folded-susceptibility}
\begin{aligned}
[\bm\chi_0(\mathbf q,z)]_{h\alpha,h'\beta}
={}&\frac1N\sum_{\mathbf k\in\mathrm{MBZ}}\sum_{\mu,\nu}
(M_h^\alpha)^*M_{h'}^\beta\\
&\times\frac{n_{\mu,\mathbf k}^{\rm occ}-n_{\nu,\mathbf k+\mathbf q}^{\rm occ}}
{z+\varepsilon_{\mu,\mathbf k}-\varepsilon_{\nu,\mathbf k+\mathbf q}} ,
\end{aligned}
\end{equation}
where $n_{\mu,\mathbf k}^{\rm occ}$ is the occupation of the reference band state. The two possible signs of the occupation difference correspond to the two transition directions in Eq.~\eqref{eq:sdw-bare-retarded-response}. The feedback has the same block $\operatorname{diag}(U/2,-2U,-2U,-2U)$ at each folded momentum. At $z=0$, the static kernel follows from Eq.~\eqref{eq:sdw-kernel} on the accessible subspace.

For zigzag order, the transverse block is independent of charge and longitudinal spin by rotation symmetry about the collinear axis. For $120^\circ$ order, introduce the local right-handed frame $\mathbf e_{\ell,1}=(-\sin\theta_\ell,\cos\theta_\ell,0)$, $\mathbf e_{\ell,2}=\hat{\mathbf z}$, and $\mathbf e_{\ell,3}=(\cos\theta_\ell,\sin\theta_\ell,0)$, where $\theta_\ell=\bm K\cdot\mathbf d_\ell$ and $\mathbf d_\ell$ is a representative position of sublattice $\ell$. The first two axes span the transverse plane. In a sublattice Fourier transform using the full site positions, the unitary transform to the folded momentum components is
\begin{equation}
\label{eq:app-folded-sublattice-transform}
(\mathsf U_p)_{h\ell}=p^{-1/2}e^{-ih\bm Q\cdot\mathbf d_\ell}.
\end{equation}
It acts separately in each charge or Cartesian spin component.

In sublattice coordinates, collect the variables to be relaxed in $\mathbf y=(\delta\bm n,\delta\mathbf m_L)$ and the retained coordinates in $\mathbf x=\delta\mathbf m_T$. Here $E_T$ and $E_L$ embed the local transverse and longitudinal components into the Cartesian spin space. Transforming the joint curvature $\bm K$ to this basis gives the block matrix $\widetilde{\bm K}$ for $(\mathbf y,\mathbf x)$. Completing the square at fixed $\mathbf x$ gives
\begin{equation}
\label{eq:app-joint-schur}
\begin{aligned}
\mathbf y_*&=-\widetilde{\bm K}_{yy}^{-1}
 \widetilde{\bm K}_{yx}\mathbf x,\\
\bm K_{\rm ang}
&=\widetilde{\bm K}_{xx}-
\widetilde{\bm K}_{xy}\widetilde{\bm K}_{yy}^{-1}
\widetilde{\bm K}_{yx}.
\end{aligned}
\end{equation}
The inverse is restricted to the accessible, stable charge and longitudinal subspace, including projection of the uniform charge direction at fixed filling. Minimizing over the charge first gives $\bm K_s$ in Eq.~\eqref{eq:sdw-charge-relaxation}. Its local spin blocks are $\bm K_{AB}=E_A^\dagger\bm K_s E_B$ for $A,B=T,L$. The subsequent elimination of $\delta\mathbf m_L$ gives Eq.~\eqref{eq:sdw-angular-kernel}, equivalent to Eq.~\eqref{eq:app-joint-schur}. The physical spin deformation associated with a transverse displacement is
\begin{equation}
\label{eq:app-angular-embedding}
\delta\mathbf m=\mathsf D\,\delta\mathbf m_T,\qquad
\mathsf D=E_T-E_L\bm K_{LL}^{-1}\bm K_{LT}.
\end{equation}
The second term is the induced longitudinal displacement. It vanishes in the collinear transverse block. In the noncollinear state it enters the matrix elements of the full local spin, including when the angular mode is excited by a Cartesian spin probe.

\subsection{Linear response and spectral conventions}
\label{app:harmonic-rpa}

The retarded RPA response follows by applying Eq.~\eqref{eq:sdw-rpa-response} to the folded band response, with $z=\omega+i\eta_{\rm b}$. Equation~\eqref{eq:app-folded-susceptibility} also applies to the N\'eel state with two folded momenta and the reference Hamiltonian in Eq.~\eqref{eq:sdw-reference-hamiltonian}. The trace measured at the physical momentum $\mathbf q+h\bm Q$ takes the diagonal folded block $h,h$ of the response after the coupled equations have been solved. For a positive source and $\omega>0$, the zero-temperature inelastic spin trace is
\begin{equation}
\label{eq:app-retarded-spectrum}
S(\mathbf q+h\bm Q,\omega)=-\frac1\pi\,
\mathrm{Im}\sum_{\alpha=x,y,z}\chi_{h\alpha,h\alpha}(\mathbf q,z).
\end{equation}
For the bare particle--hole threshold in Fig.~\ref{fig:sdw-zigzag-continuum}, the minimum is taken over positive occupied-to-empty transition energies at the chosen momentum, before dressing the response by $\bm W$. The intensity of any transition also depends on its spin vertex.

For the harmonic AVP response of the triangular states, choose two transverse axes at each site so that they form a right-handed frame with the ordered moment. The local matrix of the spin Poisson bracket in these coordinates is $|\mathbf m_\ell^{(0)}|\left(\begin{smallmatrix}0&1\\-1&0\end{smallmatrix}\right)$. Denote the direct sum of these matrices by $\bm B$. In the absence of a probe the linearized equation is $\delta\dot{\mathbf m}_T=\bm B\bm K_{\rm ang}\delta\mathbf m_T$. For positive-definite $\bm K_{\rm ang}$, $\bm B\bm K_{\rm ang}$ is similar to the anti-Hermitian matrix $\bm K_{\rm ang}^{1/2}\bm B\bm K_{\rm ang}^{1/2}$. Its nonzero eigenvalues determine the real oscillation frequencies. A spin probe $\bm v_s$ couples to the relaxed physical spin displacement in Eq.~\eqref{eq:app-angular-embedding}, so its contribution to the transverse energy gradient is $\mathsf D^\dagger\bm v_s$, with the same positive-source convention as in RPA. The corresponding retarded pole contribution in Cartesian spin space is
\begin{equation}
\label{eq:app-angular-response}
\bm\chi_{\rm AVP}^{\rm pole}(\mathbf q,z)
=\mathsf D[-iz\mathbf 1-\bm B\bm K_{\rm ang}]^{-1}
\bm B\mathsf D^\dagger .
\end{equation}
A probe can also induce a direct static longitudinal displacement when that sector is relaxed. Its projected susceptibility is real and frequency independent, so it carries no inelastic weight. Transforming the pole contribution back to folded momenta and using Eq.~\eqref{eq:app-retarded-spectrum} gives the intensity convention shared by the two triangular spectra. The AVP poles are set by the static curvature and the spin bracket and occur at both signs of frequency.

The square-lattice AVP plots instead show the two-sided classical transverse power evaluated at positive frequency. A harmonic Gaussian initial ensemble assigns variance $T/K_\perp(\mathbf q)$ to each transverse Fourier component, away from the removed zero modes. The equations of precession then give an undamped transverse autocorrelation $(2T/K_\perp(\mathbf q))\cos[\omega_{\rm AVP}(\mathbf q)t]$. With a $1/(2\pi)$ Fourier transform, its two lines each have weight $T/K_\perp(\mathbf q)$. The positive-frequency plot uses that weight without doubling and broadens the lines for display. The RPA comparison on the square lattice uses the quantum spin trace of Eq.~\eqref{eq:app-retarded-spectrum}, which accounts for the separate intensity scales in Fig.~\ref{fig:sdw-square-rpa}.

The square-lattice static kernels and harmonic AVP calculation use a $64\times64$ momentum mesh. The square-lattice RPA calculation uses a $256\times256$ electronic integration mesh. The triangular calculations use a $72\times72$ electronic integration mesh, with frequency spacing $0.005t_{\rm nn}$. The display widths are $\eta_{\rm b}/J=0.03$ for the square-lattice spectra and $\eta_{\rm b}/t_{\rm nn}=0.02$ for the triangular spectra.

\section{Nonlinear spin Hamiltonian and thermal simulations}
\label{app:nonlinear-fitting}

\subsection{Higher-order constrained response}
\label{app:nonlinear-response}

The same source inversion that yields the quadratic AVP kernel also provides a formal route to the quartic energy. Consider the frozen HF reference with the total source $\bm v$ of Eq.~\eqref{eq:mf-avp-total-field} added to its one-particle Hamiltonian. Denote the sum of its occupied eigenvalues by $\mathcal E_{\rm band}(\bm v)$. On a gapped branch, $\bm\phi=\partial\mathcal E_{\rm band}/\partial\bm v$. Let $\bm x=\delta\bm\phi$, $\bm R=\bm\chi_0^{-1}$ on the accessible subspace, and $\bm y=\bm R\bm x$. Write $\mathcal E_{\rm band}^{(n)}$ for the $n$th field derivative at $\bm v=0$, so $\mathcal E_{\rm band}^{(2)}=\bm\chi_0$. The nonlinear relation to invert is
\begin{equation}
\begin{aligned}
\bm x={}&\bm\chi_0\bm v+\frac12\mathcal E_{\rm band}^{(3)}[\bm v,\bm v]\\
&+\frac16\mathcal E_{\rm band}^{(4)}[\bm v,\bm v,\bm v]+O(\|\bm v\|^4),
\end{aligned}
\end{equation}
where the brackets indicate contractions and a free index remains on each term. To leading order $\bm v=\bm y$. Write $\bm d=\mathcal E_{\rm band}^{(3)}[\bm y,\bm y]$ and expand the source as $\bm v=\bm y+\bm v^{(2)}+\bm v^{(3)}+O(\|\bm x\|^4)$, where $\bm v^{(r)}$ has degree $r$ in $\bm x$. Matching terms in the band response gives
\begin{equation}
\label{eq:app-nonlinear-source-coefficients}
\begin{aligned}
\bm v^{(2)}&=-\frac12\bm R\bm d,\\
\bm v^{(3)}&=-\bm R\left(
\mathcal E_{\rm band}^{(3)}[\bm y,\bm v^{(2)}]
+\frac16\mathcal E_{\rm band}^{(4)}[\bm y,\bm y,\bm y]\right).
\end{aligned}
\end{equation}
The derivatives and contractions here are taken in the retained invertible channels of Appendix~\ref{app:constrained-response}. The first term in the cubic source comes from reinserting the second-order correction into the quadratic response.

The Legendre subtraction of the source energy, together with the quadratic Hubbard interaction contribution, gives $F^{(2)}=\bm x^{\mathsf T}(\bm W-\bm R)\bm x/2$ as before. The cubic and quartic terms in the independent Cartesian deviations are
\begin{align}
F^{(3)}&=\frac16\mathcal E_{\rm band}^{(3)}[\bm y,\bm y,\bm y],\\
F^{(4)}&=\frac1{24}\mathcal E_{\rm band}^{(4)}[\bm y,\bm y,\bm y,\bm y]
-\frac18\bm d^{\mathsf T}\bm R\bm d .
\end{align}
The last term is generated by the nonlinear source inversion. To obtain the coefficients of Eq.~\eqref{eq:sdw-nonlinear-amplitude-expansion}, these Cartesian terms must be composed with the local length and angle coordinates. In the fixed-length N\'eel case this gives $\delta m_i^z=-\epsilon_i|\mathbf m_i^\perp|^2/(2m_s)+O(|\mathbf m_i^\perp|^4)$. Consequently, the Cartesian cubic term with two transverse indices and one longitudinal index, and the quadratic longitudinal energy, both contribute at fourth angular order. The fit uses constrained energies and torques along fixed-length textures, so these geometrical contributions enter together.

If the lengths are relaxed, let $\bm\ell_{\rm lin}(\bm\pi)=-\bm K_{LL}^{-1}\bm K_{LT}\bm\pi$ be their harmonic response and let $\bm g_L(\bm\pi)=\partial_{\bm\ell}F^{(3)}(\bm\ell_{\rm lin},\bm\pi)$ in the length and angle coordinates. Since the quadratic energy is stationary about $\bm\ell_{\rm lin}$, the next change in length is $-\bm K_{LL}^{-1}\bm g_L$ through second order. Substitution gives the relaxed angular terms
\begin{align}
F_{\rm ang}^{(3)}(\bm\pi)
&=F^{(3)}(\bm\ell_{\rm lin},\bm\pi),\nonumber\\
F_{\rm ang}^{(4)}(\bm\pi)
&=F^{(4)}(\bm\ell_{\rm lin},\bm\pi)
-\tfrac12\bm g_L^{\mathsf T}\bm K_{LL}^{-1}\bm g_L .
\end{align}
Thus in the noncollinear case the harmonic shift of the amplitudes feeds into both cubic and quartic angular terms. In the collinear case $\bm\ell_{\rm lin}=0$ and the quartic correction reduces to Eq.~\eqref{eq:sdw-collinear-amplitude-relaxation}. The N\'eel coefficients below are obtained with $\bm\ell=0$ at each imposed orientation.

\subsection{Spatial interactions and fit validation}
\label{app:spatial-invariants}

In Eq.~\eqref{eq:nonlinear-general-bond-expansion}, the two sums run independently over unordered site pairs. The factor $1/2$ accompanies the symmetric bond-pair coefficient $\mathcal K_{ijkl}$. The cluster coefficients $c_\alpha$ are defined with the multiplicities given by the explicit lattice sums below.

For the bond distortion in Eq.~\eqref{eq:nonlinear-bond-distortion}, define $D_i^\nu=D_{i,i+\hat{\boldsymbol\nu}}$ and $C_i^\nu=D_{i,i+2\hat{\boldsymbol\nu}}$ for $\nu=x,y$. The diagonal distortions are $D_i^+=D_{i,i+\hat{\mathbf x}+\hat{\mathbf y}}$ and $D_i^-=D_{i,i+\hat{\mathbf x}-\hat{\mathbf y}}$. The seven operators in Eq.~\eqref{eq:nonlinear-spin-hamiltonian} are
\begin{equation}
\label{eq:nonlinear-spatial-invariants}
\begin{aligned}
\mathcal O_1 &= \sum_i \big[(D_i^x)^2+(D_i^y)^2\big],\\
\mathcal O_2 &= \sum_i \big[(D_i^+)^2+(D_i^-)^2\big],\\
\mathcal O_3 &= \sum_i \big[(C_i^x)^2+(C_i^y)^2\big],\\
\mathcal O_4 &= \sum_i (D_i^x+D_{i-\hat{\mathbf x}}^x)(D_i^y+D_{i-\hat{\mathbf y}}^y),\\
\mathcal O_5 &= \sum_i (D_i^xD_{i+\hat{\mathbf y}}^x+D_i^yD_{i+\hat{\mathbf x}}^y),\\
\mathcal O_6 &= \sum_i (D_i^xD_{i-\hat{\mathbf x}}^x+D_i^yD_{i-\hat{\mathbf y}}^y),\\
\mathcal O_7 &= \sum_i D_i^+D_{i+\hat{\mathbf y}}^- .
\end{aligned}
\end{equation}
The sums run over periodic sites and fix the bond multiplicities. For example, $\mathcal O_4$ counts four perpendicular pairs per central site, and $\mathcal O_7$ counts the crossing pair of diagonals once per plaquette. These conventions set the normalization of the coefficients in Table~\ref{tab:nonlinear-fit-coefficients}.

The offsite pair couplings are obtained by inverse Fourier transformation of $K_\perp(\mathbf q)$. A constant shift in momentum space only changes the onsite coefficient, whose contribution is constant at fixed moment length. With $s_i=|\mathbf m_i^\perp|^2$, expanding the fixed-length constraint gives
\begin{align}
E_{\rm pair}^{(2)}
&=-\frac12\sum_{i<j}\mathcal J_{ij}\epsilon_i\epsilon_j
|\epsilon_i\mathbf m_i^\perp-\epsilon_j\mathbf m_j^\perp|^2,\\
E_{\rm pair}^{(4)}
&=-\frac{1}{8m_s^2}\sum_{i<j}\mathcal J_{ij}\epsilon_i\epsilon_j(s_i-s_j)^2.
\end{align}
Fourier transformation of the first line gives $\mathcal J(\mathbf q)-\mathcal J(\bm Q)$, which we match to the transverse kernel in Eq.~\eqref{eq:neel-spin-curvatures}. The second line is fixed by the same pair kernel. If $d_{ij}=|\epsilon_i\mathbf m_i^\perp-\epsilon_j\mathbf m_j^\perp|^2/(2m_s^2)$ denotes the leading part of $D_{ij}$, the complete quartic angular term of the model is
\begin{equation}
\label{eq:nonlinear-angular-fourth-order}
\mathcal H_{\rm eff}^{(4)}=E_{\rm pair}^{(4)}+\sum_{\alpha=1}^7c_\alpha\mathcal O_\alpha[d].
\end{equation}

For each constrained HF texture, the fit targets the energy residual $F-F_0-E_{\rm pair}[D]$ and the torque residual after subtracting the torque generated by $E_{\rm pair}[D]$. The $c_\alpha$ enter both fits linearly. An energy column is $\mathcal O_\alpha[D]$ evaluated on the texture, and the corresponding torque column at site $i$ is $-\mathbf m_i\times\partial\mathcal O_\alpha[D]/\partial\mathbf m_i$. The residual torque probes the directional derivative of the same energy used in the fit, with the cross product enforcing the fixed-length constraint.

The calibration data comprise 45 constrained HF textures on a $12\times12$ lattice, with root-mean-square angular deviations of $0.10$, $0.18$, and $0.28$ rad. The fit uses 20 of the lower-amplitude textures and reserves the remaining 25 for validation. Two additional constraints fix the quartic coefficients of a static $X$/$Y$ texture, computed separately on a $24\times24$ lattice. Its transverse components are $m_i^x=a(-1)^{x_i}$ and $m_i^y=b(-1)^{y_i}$, with $m_i^z=\epsilon_i\sqrt{m_s^2-a^2-b^2}$. Its energy per site through fourth order is
\begin{equation}
\label{eq:nonlinear-static-calibration}
\frac{F-F_0}{N}
=\frac{K_\perp(X)}{2}(a^2+b^2)
+\frac{u}{4}(a^4+b^4)+\frac{v}{2}a^2b^2 ,
\end{equation}
with $u/t_{\rm nn}=8.0003107$ and $v/t_{\rm nn}=-15.2679412$. Matching the $a^4+b^4$ and $a^2b^2$ coefficients of the full model to this texture gives two linear constraints on the $c_\alpha$, after including the pair contribution in Eq.~\eqref{eq:nonlinear-angular-fourth-order}. The fit values are given in Table~\ref{tab:nonlinear-fit-coefficients}.

\begin{table}[t]
\caption{\label{tab:nonlinear-fit-coefficients}Fitted nonlinear coefficients at $U/t_{\rm nn}=4$ for the bond sums of Eq.~\eqref{eq:nonlinear-spatial-invariants}. Rows 1--7 correspond to panels (a)--(g) of Fig.~\ref{fig:nonlinear-four-spin}.}
\begin{ruledtabular}
\begin{tabular}{clr}
$\alpha$ & Bond geometry & $c_\alpha/t_{\rm nn}$ \\
\hline
1 & Nearest-neighbor square & $ 0.0076407944$ \\
2 & Diagonal square & $ 0.0050936556$ \\
3 & Distance-two axial square & $ 0.0008120499$ \\
4 & Perpendicular bonds & $-0.0024526120$ \\
5 & Opposite plaquette edges & $ 0.0054747362$ \\
6 & Opposite collinear bonds & $ 0.0026599672$ \\
7 & Crossing diagonals & $-0.0188521674$ \\
\end{tabular}
\end{ruledtabular}
\end{table}

The relative root-mean-square errors of the nonlinear energy residual are $5.1\%$ on the fit textures and $6.0\%$ on the held-out textures. The corresponding errors of the nonlinear torque residual are $25.9\%$ and $27.4\%$. The residuals measure the corrections to the pair model. The fitted $c_\alpha$ are transferred to the $100\times100$ calculation, with the harmonic kernel recalculated on that lattice's momentum mesh.

\subsection{Thermal sampling, dynamics, and spectral estimation}
\label{app:thermal-numerics}

The canonical distribution in Eq.~\eqref{eq:nonlinear-thermal-ensemble} is sampled by Hamiltonian Monte Carlo on the product of spin spheres. Gaussian auxiliary momenta tangent to the spheres generate proposals via reversible geodesic integration, followed by a Metropolis test. Proposal parameters are adapted during the initial equilibration. After discarding equilibration, separated samples from independently seeded chains provide the starting orientations for real-time trajectories. The auxiliary momenta are discarded at this point. A common rotation can align the initial staggered moment with the reference axis while preserving the energy and the spin-trace spectrum.

The real-time trajectories follow Eq.~\eqref{eq:sdw-precession} with $\mathcal H_{\rm eff}$ as the energy. The full spin Poisson bracket also contributes to the dynamics at finite angle. In the transverse chart $\{m_i^x,m_j^y\}=\delta_{ij}m_i^z$, so the coefficient relating a transverse energy derivative to precession changes with the local canting. The trajectories use the actual instantaneous $\mathbf m_i$ in the torque. The integration uses fourth-order Runge--Kutta steps, with the spin lengths restored after each full step and the energy drift monitored. If the integrator step is $\Delta t$ and the recording stride is $s$, then $\delta t=s\Delta t$ is the sampling interval and the $N_t$ samples give a frequency spacing of $2\pi/(N_t\delta t)$.

For trajectory $r$, we subtract the time average $\overline m_{\mathbf q,r}^a$ from each Fourier component and use a Hann window $w_\ell$ on the $N_t$ recorded samples. The corresponding amplitude and averaged power are
\begin{align}
A_{\mathbf q,r}^a(\omega_k)
&=\sum_{\ell=0}^{N_t-1}w_\ell
\big[m_{\mathbf q,r}^a(t_\ell)-\overline m_{\mathbf q,r}^a\big]e^{i\omega_k t_\ell},\\
\widehat S_{\rm cl}(\mathbf q,\omega_k)
&=\frac{\delta t}{2\pi R\sum_\ell w_\ell^2}
\sum_{r=1}^R\sum_{a=x,y,z}|A_{\mathbf q,r}^a(\omega_k)|^2 .
\end{align}
Here $R$ is the number of trajectories, $t_\ell=\ell\delta t$, and $\omega_k=2\pi k/(N_t\delta t)$. The signed-frequency powers are symmetrized and the positive-frequency half is displayed with its original normalization. Subtracting the time mean removes elastic weight and suppresses frequencies below the observation-time scale. The time record and window determine the spectral resolution. For a classical harmonic mode the variance is proportional to $T$, so its contribution to the spectral power has the same factor. This motivates plotting $J^2\widehat S_{\rm cl}/T$ in Fig.~\ref{fig:nonlinear-thermal-spectra}. The linewidths in these plots combine the effects of mode interactions, dephasing across trajectories, and finite-time resolution.

\bibliography{ref}

\end{document}